\documentclass[aps,prl,twocolumn,superscriptaddress,showkeys,floatfix]{revtex4-2}
\usepackage{graphicx,amsmath,amssymb,bm,xcolor}
\usepackage[
draft=false,
bookmarks=true,
bookmarksnumbered=false,
bookmarksopen=false,
bookmarksopenlevel=4,
colorlinks=true,
anchorcolor=black,
citecolor=blue,
filecolor=magenta,
linkcolor=blue,
linkbordercolor={1 0 0},
urlcolor=blue,
pdfborder={0 0 1},
pdftitle={},
pdfauthor={},
pdfsubject={},
pdfkeywords={},
pdfpagemode=UseThumbs,
]{hyperref}
\usepackage{orcidlink}%include after hyperref
\newcommand{\up}{\uparrow}\newcommand{\dn}{\downarrow}
\newcommand{\jj}{\bm{j}}\newcommand{\vv}{\bm{v}}\newcommand{\kk}{\bm{k}}\newcommand{\qq}{\bm{q}}
\newcommand{\asA}{\alpha^{s}_{\rm A}}\newcommand{\aoA}{\tilde\alpha^{s}_{\rm A}}\newcommand{\ssA}{\sigma^{s}_{\rm A}}

\begin{document}
\title{Antisymmetric spin transport in antiferroaxial altermagnets}

\author{Hikaru Watanabe
        \orcidlink{0000-0001-7329-9638}
        } 
\affiliation{Graduate School of Engineering, Hokkaido University, Sapporo 060-8628, Japan}
\date{\today}

\begin{abstract}
Altermagnets enable spin-current generation without spin-orbit coupling (SOC), as exemplified by the spin-splitter effect in $d$-wave altermagnets.
We show that $g$- and $i$-wave antiferroaxial altermagnets allow a purely antisymmetric linear spin response in the basal plane.
Although permitted by symmetry, the response vanishes for any spin-conserving static one-body Hamiltonian in the absence of SOC and orbital magnetism. Electron-electron collisions enable both spin Hall and spin Nernst effects.
In a two-dimensional model, the effects scale as $T^2$ and $T^3\log(T_0/T)$, respectively, in the impurity-dominated ballistic regime. Candidate materials for their observation are discussed.
\end{abstract}
\maketitle

\begin{figure}[t]
\includegraphics[width=\linewidth]{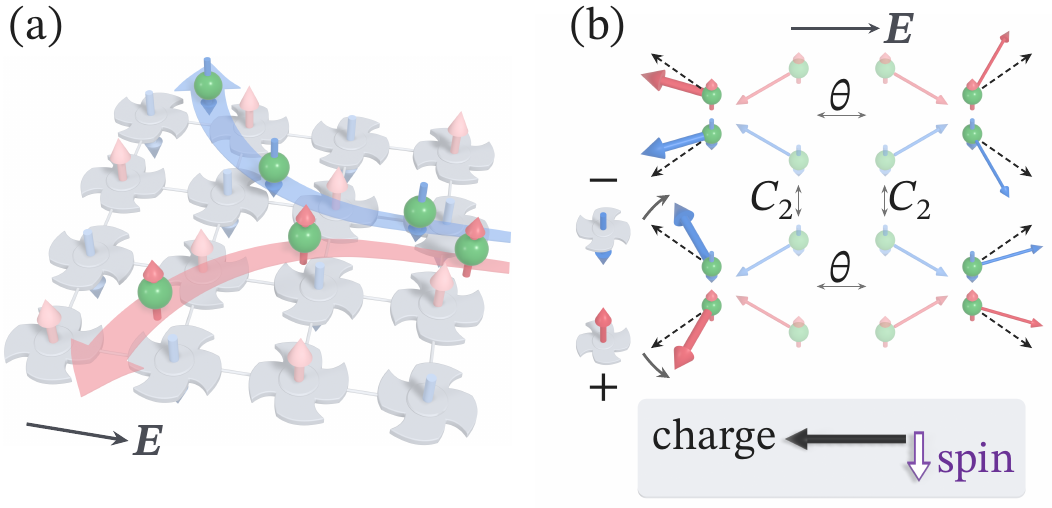}
\caption{
        Transverse spin current originating in antiferroaxial altermagnets.
        (a) Antiferroaxial altermagnet, where the local rotations (pinwheels) and the spins (pale arrows) alternate together.
        Electrons (green spheres) with up (red) and down (blue) spins drift opposite to the electric field $\bm{E}$ and are deflected oppositely.
        (b) Four collisions between opposite spins.
        Translucent and opaque spheres denote the electrons before and after the collision, and arrows their velocities.
        The initial states are related by the time-reversal ($\theta$) and spin-rotation ($C_2$) operations, only whose product is retained in the ordered state.
        The ferroaxial anisotropy, whose sign ($\pm$) is locked with the spins, deflects the up- and down-spin electrons oppositely from the directions without the magnetic order (dashed arrows).
        Under $\bm{E}$, more electrons move opposite to it, and their collisions (thick arrows) leave the spin current perpendicular to the charge one (bottom).}
\label{fig:concept}
\end{figure}

\textit{Introduction---}
Spin-current generation without relativistic spin-orbit coupling (SOC) is a hallmark of altermagnets~\cite{Smejkal2022a,Smejkal2022b,Jungwirth2026}.
In $d$-wave altermagnets, electrons with opposite spins flow in different directions owing to the momentum-dependent spin splitting, and a transverse spin current appears in the linear response to the electric field~\cite{Wu2007,Naka2019,GonzalezHernandez2021,Ma2021mu} and to the temperature gradient~\cite{Yi2025}.
As in the planar Hall effect, it stems from the anisotropic conductivity of each spin sector, and is described by the symmetric part of the spin conductivity tensor~\cite{Zelezny2017}.
Such a response has been reported in Mn$_5$Si$_3$~\cite{Mencos2026} and RuO$_2$~\cite{Bose2022,Bai2022,Karube2022}, although the magnetic order of the latter has been under debate~\cite{Hiraishi2024,Kessler2024}.
In $g$- and $i$-wave altermagnets, by contrast, each spin sector retains a rotation axis higher than twofold, forbidding the spin-alternating nematicity in the plane perpendicular to it as well as the known SOC-free linearspin-current response.
The spin current has accordingly been sought in the nonlinear responses~\cite{Ezawa2025} or by lowering the symmetry with the strain, which converts the $g$-wave spin splitting into the $d$-wave one~\cite{Belashchenko2025,Karetta2025,Song2026}.

These approaches rely on the symmetric part, and do not address the antisymmetric part, to which we refer as the spin Hall effect below.
The symmetry analysis based on the spin space group has shown that the magnetic spin Hall effect, which is odd under the time-reversal operation ($\theta$), is allowed in collinear magnets even without SOC~\cite{Watanabe2024}.
It is characterized by the product of the spin and a $\theta$-even axial vector in the orbital space, that is, by the spin-dependent ferroaxial anisotropy.
The ferroaxial anisotropy~\cite{Hlinka2016,Cheong2018,Jin2020,HayamiKusunose2024,Yang2025,Kimura2026} gives rise to the transverse correlation between various physical quantities~\cite{Kaganov1979,Grabner1960,Nasu2022,Hayami2023,Inda2023,Kurumaji2023,DayRoberts2025,Inda2026,Watanabe2026,Chatzikyriakou2026}, as demonstrated in recent experiments~\cite{Nakamura2024,Jiang2026,Edwards2026,Okamura2026}.
When it is opposite between the two spin sectors, the antisymmetric responses, if any, cancel out for the charge current and add up for the spin current, giving rise to a pure transverse spin current.
Such anisotropy is realized in antiferroaxial altermagnets~\cite{Liu2026} [Fig.~\ref{fig:concept}(a)], among which we focus on the $g$- and $i$-wave ones to eliminate the known spin-splitter effect arising from the $d$-wave spin splitting.

In this Letter, we demonstrate an unconventional spin Hall effect without SOC in these altermagnets.
The magnetic spin Hall effect~\cite{Zelezny2017,Kimata2019} has been attributed to the vorticity of the spin current in the Fermi sea~\cite{Mook2020}.
In collinear magnets without SOC, however, the $S_z$ conservation forbids the vorticity, and thus the symmetry-allowed effect calls for another mechanism.
It is shown that the identified response is enabled by the electron-electron scattering, which directly couples the two spin sectors while conserving the spin.
The response is different from the drag effect in the layered systems of $d$-wave altermagnets, where the transverse current stems from the orientation of the spin-split Fermi surfaces~\cite{Lin2025}.
We further extend this finding to the spin Nernst effect, to which even the scattering between electrons with the same spin contributes, similarly to the nonmagnetic Nernst effect in ferroaxial metals~\cite{Kaganov1979,Kuwabara2026}.
Both effects are forbidden for any static one-body Hamiltonian conserving the spin, and we clarify the low-temperature laws and the magnitude due to the electron-electron scattering for a minimal model of the $g$-wave altermagnet.

\textit{Symmetry and reciprocity---}
Let us consider a collinear magnet without SOC, where the numbers $N_\up$ and $N_\dn$ of the electrons with the spin $s_i=\pm1$ are conserved separately.
In the absence of the orbital magnetic field and order, the system retains the symmetry of the collinear spin space group~\cite{Brinkman1966,Litvin1974,Smejkal2022a,Liu2022,Yuan2020,Yuan2021,Turek2022}, where the spin is decoupled from the spatial operations.
We define the spin current as $\jj^s=\jj_\up-\jj_\dn=-(e/V)\sum_is_i\vv_i$ in the same units as the charge current, where $-e$, $V$, and $\vv_i$ are the electron charge, the volume, and the velocity.
Its linear response is written as
\begin{equation}
j^{s}_i=\sigma^{s}_{ij}E_j+\alpha^{s}_{ij}(-\partial_jT).
\label{def}
\end{equation}
We analyze the response by the spin point group $\mathcal{G}=\mathcal{H}\cup g\mathcal{H}$, where $\mathcal{H}$ preserves each spin sector, and the coset $g\mathcal{H}$ exchanges the two sectors.
Following Ref.~\cite{Shinohara2024}, we write the symmetry operations as $(R,R_{\rm sp})$, where $R$ and $R_{\rm sp}$ act on the real and spin spaces, respectively.
We have $R_{\rm sp}=E$ (identity) in $\mathcal{H}$ and $R_{\rm sp}=C_2$ in $g\mathcal{H}$, where $C_2$ is the twofold spin rotation about an axis perpendicular to the spins.
Let us take the tetragonal case $\mathcal{G}={}^{1}4/{}^{1}m{}^{2}m{}^{2}m$ as an example, where the superscripts $1$ and $2$ denote $R_{\rm sp}=E$ and $C_2$, respectively~\cite{Litvin1977}.
The subgroup $\mathcal{H}=(4/m,E)$ is generated by the fourfold rotation $(4_z,E)$ and the spatial inversion $(\bar{1},E)$, whereas $g=(m_x,C_2)$ combines the spin rotation with the mirror reflection whose plane contains the $z$ axis.
Since $\mathcal{H}$ is ferroaxial and has a rotation axis higher than twofold~\cite{Hlinka2016}, only the isotropic tensor $\delta_{ij}$ and the antisymmetric tensor $\epsilon_{ij}$ are allowed in the basal plane for each spin sector.
The operation $g$ relates the two spin sectors, between which $\epsilon_{ij}$ changes its sign whereas $\delta_{ij}$ does not.
Thus, the isotropic part contributes only to the charge current, and the spin current is carried only by the antisymmetric part, $\ssA=(\sigma^s_{xy}-\sigma^s_{yx})/2$ and $\asA=(\alpha^s_{xy}-\alpha^s_{yx})/2$.

Besides ${}^{1}4/{}^{1}m{}^{2}m{}^{2}m$ (planar $g$ wave), the same argument holds for ${}^{1}\bar{3}{}^{2}m$ with $\mathcal{H}=(\bar{3},E)$ (bulk $g$ wave) and ${}^{1}6/{}^{1}m{}^{2}m{}^{2}m$ with $\mathcal{H}=(6/m,E)$ (planar $i$ wave).
In the $g$-wave altermagnets CrSb and MnTe with ${}^{2}6/{}^{2}m{}^{2}m{}^{1}m$~\cite{Smejkal2022a}, however, $\mathcal{H}=(\bar{3}m,E)$ is not ferroaxial, and the antisymmetric part is forbidden as well.
In tetragonal $d$-wave altermagnets, by contrast, the fourfold rotation is combined with the spin rotation as $(4_z,C_2)$, which forbids the antisymmetric part and allows only the symmetric one responsible for the spin-splitter effect~\cite{GonzalezHernandez2021}.
The two responses are thus mutually exclusive in the tetragonal systems, whereas both are allowed in the orthorhombic $d$-wave ones with ${}^{2}m{}^{2}m{}^{1}m$.

The reciprocity imposes a further constraint.
Let $\sigma^{\sigma\sigma'}_{ij}$ be the conductivity relating the current of the spin $\sigma$ to the field acting on the spin $\sigma'$.
The $\theta$ operation combined with the spin rotation is preserved in the absence of orbital magnetism, and leads to the Onsager relation
\begin{equation}
\sigma^{\sigma\sigma'}_{ij}=\sigma^{\sigma'\sigma}_{ji}.
\label{ons}
\end{equation}
Together with the above symmetry, the spin-resolved conductivity takes the form
\begin{equation}
\begin{pmatrix}\sigma^{\up\up}&\sigma^{\up\dn}\\ \sigma^{\dn\up}&\sigma^{\dn\dn}\end{pmatrix}
=\begin{pmatrix}\sigma_1I&\sigma_2I+b\epsilon\\ \sigma_2I-b\epsilon&\sigma_1I\end{pmatrix},
\label{mat}
\end{equation}
where $I$ is the unit matrix and $\epsilon_{xy}=1$.
The antisymmetric part appears only between the opposite spins, and we obtain $\ssA=2b$ without the charge Hall conductivity.
While $\sigma_2$ describes the conventional spin Coulomb drag~\cite{DAmico2000}, $b$ is its antisymmetric counterpart.
The obtained transverse response is $\theta$-odd, and hence shows the dissipative nature~\cite{Freimuth2014,Zelezny2017SOT} in stark contrast to the Berry-curvature mechanism ($\theta$-even).

\textit{Antisymmetric spin transport from electron correlation---}
We begin with the independent electrons described by a static one-body Hamiltonian conserving the spin, where only the elastic scattering takes place.
The two spin sectors are then decoupled from each other, that is, $b=0$ in Eq.~\eqref{mat}, and $\ssA$ is forbidden.
The same holds for $\asA$, which is determined by the conductivity in this case~\cite{Smrcka1977,Jonson1980,SM}\nocite{Zhang2018,Hu2025,Ogata2019,Yu2026,Schattner2016,Shi2006,Shitade2022,Shitade2025,Shitade2022b,Autieri2025,Flensberg1995,Allen1978,Kiely2021,Hofmann2023}.
The absence holds irrespective of the strength of the disorder and the interband effects, and excludes the side jump and the skew scattering by scalar impurities as well~\cite{SM}.

The electron-electron scattering, by contrast, couples the two spin sectors while conserving the spin.
We represent the Coulomb interaction by the on-site repulsion $U\sum_i n_{i\up}n_{i\dn}$ in this Letter, whereas Eqs.~\eqref{colls}--\eqref{bound} below do not rely on its form.
In a collision, a spin-up electron and a spin-down electron exchange the momentum $\qq$ and the energy, $(\kk_1\up,\kk_2\dn)\to(\kk_1+\qq\up,\kk_2-\qq\dn)$.
Such collisions are responsible for the spin Coulomb drag~\cite{DAmico2000,Weber2005} and, together with SOC, for the spin Hall drag~\cite{Badalyan2009}.
The linearized Boltzmann equation leads to~\cite{EM}
\begin{align}
\ssA&=-\frac{e^2}{T}\sum_{c}R_c\,\bigl(\Delta_c\bm{r}^{\up}\times\Delta_c\bm{r}^{\dn}\bigr)_z,\label{colls}\\
\asA&=\frac{e}{2T^2}\sum_{c}R_c\,\bigl(\Delta_c\bm{r}^{s}\times\Delta_c\bm{r}^{h}\bigr)_z,
\label{coll}
\end{align}
where $c$ labels a collision process, that is, the set of the initial and final states, with the equilibrium rate $R_c$ per volume, and we take $\hbar=k_{\rm B}=1$.
Here, $\Delta_c\bm{r}^{\sigma}$ is the change of $\sum\bm{r}$ in the spin sector $\sigma$ with the mean free path $\bm{r}$, that is, $\Delta_c\bm{r}^{\up}=\bm{r}_{\kk_1+\qq\up}-\bm{r}_{\kk_1\up}$ and $\Delta_c\bm{r}^{\dn}=\bm{r}_{\kk_2-\qq\dn}-\bm{r}_{\kk_2\dn}$ for the above collision.
We define $\Delta_c\bm{r}^s=\Delta_c\bm{r}^\up-\Delta_c\bm{r}^\dn$, and $\Delta_c\bm{r}^{h}$ is the change of $\sum\xi\bm{r}$ with the quasiparticle energy $\xi$ measured from the chemical potential $\mu$.
Equation~\eqref{colls} is exact within the linearized Boltzmann equation, whereas Eq.~\eqref{coll} is the leading term in the electron-electron scattering.
When the impurity scattering with the relaxation time $\tau_{\rm imp}$ dominates, we have $\bm{r}=\tau_{\rm imp}\vv$, and Eq.~\eqref{colls} is reduced to the Aslamazov-Larkin-type formula of the Coulomb drag~\cite{Lin2025}.
We neglect the heat current carried by the interaction, whose contribution is of higher order in $\tau_{\rm imp}^{-1}$ for the on-site repulsion~\cite{Paul2003,Kontani2003,Freericks2007}.

The momentum changes $\pm\qq$ of the two electrons are opposite, whereas their velocity changes are not antiparallel on a lattice, and the cross product can be nonzero.
Under the electric field, a collision is biased against its reverse process in proportion to the change of the charge current, and the collisions relaxing the charge current generate the spin current in the perpendicular direction [Fig.~\ref{fig:concept}(b)].
Since each collision makes a nonnegative contribution to the entropy production, the collisions reduce the dissipation under any fixed driving fields, which leads to the bound~\cite{EM}
\begin{equation}
|\ssA|\leq\sqrt{|\Delta\sigma_{xx}|\,|\Delta\sigma^{ss}_{xx}|}.
\label{bound}
\end{equation}
Here, $\Delta\sigma_{xx}$ and $\Delta\sigma^{ss}_{xx}$ are the changes due to the collisions in the charge conductivity and in the spin conductivity $\sigma^{ss}_{ij}$ defined by $j^s_i=\sigma^{ss}_{ij}E^s_j$, respectively, where the field $\bm{E}^s$ acts oppositely on the two spins as $\bm{E}_\up=-\bm{E}_\dn=\bm{E}^s$.
The spin Hall effect thus requires that the collisions relax both charge and spin currents, and is absent under Galilean invariance.
The scattering between electrons with the same spin changes the current of only one spin sector, and affects $\ssA$ only through $\bm{r}$.
It does contribute to $\asA$, since the change of the heat flow is weighted by the energies $\xi$ and is generally not parallel to that of the particle flow.

\textit{Model study---}
We consider a two-sublattice collinear magnet on the square lattice with the staggered rotation, whose minimal Hamiltonian~\cite{Kusunose2023,Roig2024} for the spin $s=\pm1$ is given by
\begin{align}
H_s(\kk)=&-2t_2(\cos k_x+\cos k_y)-4t\cos\tfrac{k_x}{2}\cos\tfrac{k_y}{2}\,\tau_x\notag\\
&+\bigl[8\delta\sin k_x\sin k_y(\cos k_x-\cos k_y)-sJ\bigr]\tau_z,
\label{ham}
\end{align}
where $\bm\tau$ is the Pauli matrix for the sublattice, and $J$ is the exchange splitting.
The parameter $\delta$ represents the antiferroaxiality, that is, the hopping modulated by the staggered rotation, whose axial vector alternates between the sublattices.
The product $\delta J$ gives rise to the $g$-wave spin splitting with the spin point group ${}^{1}4/{}^{1}m{}^{2}m{}^{2}m$, and both responses are odd in $\delta$ and in $J$.
In units of $t$ and the lattice constant, we adopt $t_2=0.3$, $\delta=0.1$, and $J=1$.
We assume $t=0.3$~eV when converting the units, for which $J=0.3$~eV and $T=0.1$ corresponds to approximately $350$~K.

\begin{figure}[t]
\includegraphics[width=\linewidth]{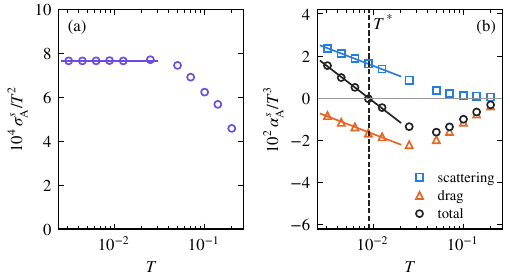}
\caption{Low-temperature behavior at $\mu=1.2$.
(a) $\ssA/T^2$ in units of $e^2U^2\tau_{\rm imp}^2$.
(b) $\asA/T^3$ in units of $eU^2\tau_{\rm imp}^2$.
The solid lines in (b) have the slope against $\ln(1/T)$ determined by the Fermi-surface geometry, that is, $a$ for each part and $2a$ for the total.
The dashed line denotes $T^*\simeq9\times10^{-3}$, which corresponds to approximately $30$~K for $t=0.3$~eV.}
\label{fig:ee}
\end{figure}

The on-site repulsion causes only the collisions between the opposite spins, whose amplitude depends on the momentum through the sublattice components of the Bloch states.
Thus, the contribution of the collisions between the same spins to $\asA$ is not included.
In the regime $\tau_{ee}^{-1}\ll\tau_{\rm imp}^{-1}\ll T\ll E_{\rm F}$, where $\tau_{ee}^{-1}$ is the electron-electron scattering rate and $E_{\rm F}$ is the Fermi energy, we obtain
\begin{equation}
\ssA\simeq c\,e^2U^2\tau_{\rm imp}^2T^2,\quad \asA\simeq 2a\,eU^2\tau_{\rm imp}^2T^3\ln\frac{T^*}{T},
\label{ee}
\end{equation}
where $c$, $a$, and $T^*$ are determined by the electronic structure.
Figure~\ref{fig:ee} shows the results at $\mu=1.2$, where $\ssA$ amounts to about $12\%$ of the bound in Eq.~\eqref{bound}.
The spin Hall conductivity follows the ordinary phase space of the electron-electron scattering, whereas the logarithm in the spin Nernst coefficient originates from the forward scattering between electrons with parallel velocities, which is characteristic of two dimensions~\cite{Giuliani1982}.
In each collision, the spin and heat currents in $\asA$ are changed either in the same spin sector (scattering part) or in the different ones (drag part).
The two parts contain the logarithm with the same coefficient $a$, which is determined by the geometry of the Fermi surface~\cite{SM}.
At $\mu=1.2$, the collisions with large $|\qq|$ add to the drag part a term without the logarithm, whose sign is opposite to that of the logarithm.
The logarithm dominates below $T^*$, and $\asA$ changes its sign upon cooling if $\tau_{\rm imp}^{-1}\ll T^*$.

\begin{figure}[t]
\includegraphics[width=\linewidth]{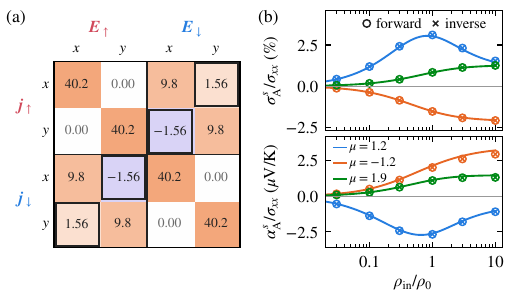}
\caption{Onsager relation in the numerical solution of the Boltzmann equation at $T=0.1$, where the collision operator is not presumed to be symmetric.
(a) Spin-resolved conductivity divided by the charge conductivity (\%) at $\mu=1.2$ and $\rho_{\rm in}=\rho_0$.
The frames denote $\pm b$.
(b) Forward responses $\ssA$ and $\asA$ (circles) and the inverse ones $(\bar\sigma^s_{yx}-\bar\sigma^s_{xy})/2$ and $(\bar\alpha^s_{yx}-\bar\alpha^s_{xy})/2$ (crosses).
The lines are obtained from the symmetric collision operator.
Here, $\rho_{\rm in}=1/\sigma_{xx}-\rho_0$ is the resistivity due to the electron-electron scattering, and $\rho_0$ is the residual resistivity.}
\label{fig:rec}
\end{figure}

We next confirm that the numerical solution satisfies the Onsager relation~\eqref{ons}, which is built in Eqs.~\eqref{colls} and \eqref{coll} owing to the detailed balance~\cite{EM}.
Here, we linearize the loss and gain terms of the collision integral separately without presuming the symmetry.
In addition to the forward responses in Eq.~\eqref{def}, we calculate the inverse ones, that is, the charge current $j_i=\bar\sigma^s_{ij}E^s_j$ and the heat current $j^h_i=T\bar\alpha^s_{ij}E^s_j$ under the field $\bm{E}^s$, for which the Onsager relation requires $\bar\sigma^s_{ij}=\sigma^s_{ji}$ and $\bar\alpha^s_{ij}=\alpha^s_{ji}$.
Within the numerical accuracy~\cite{SM}, the antisymmetric part appears only between the opposite spins [Fig.~\ref{fig:rec}(a)], and the inverse responses coincide with the forward ones [Fig.~\ref{fig:rec}(b)].

\begin{figure}[t]
\includegraphics[width=\linewidth]{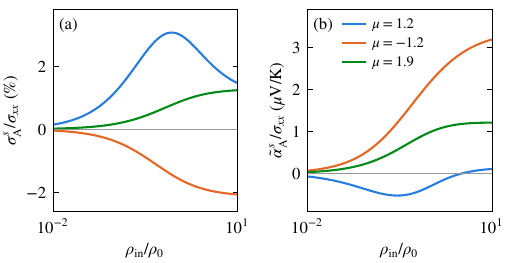}
\caption{(a) Spin Hall angle $\ssA/\sigma_{xx}$ and (b) spin Nernst coefficient at zero charge current $\aoA/\sigma_{xx}$ at $T=0.1$, obtained by solving the linearized Boltzmann equation without the expansion in the collisions.
The ratio $\rho_{\rm in}/\rho_0$ is varied through $\tau_{\rm imp}$.
The colors are common to both panels.}
\label{fig:mag}
\end{figure}

The lowest order in the collisions overestimates the responses when $\rho_{\rm in}$ is comparable to $\rho_0$.
We therefore estimate the magnitude by solving the linearized Boltzmann equation without the expansion in the collisions (Fig.~\ref{fig:mag})~\cite{SM}.
The spin Hall angle $\ssA/\sigma_{xx}$ is proportional to $\rho_{\rm in}/\rho_0$ for $\rho_{\rm in}\ll\rho_0$, and reaches $1\%$--$3\%$ when $\rho_{\rm in}$ is comparable to or larger than $\rho_0$.
For $U=2$ ($0.6$~eV) and $\tau_{\rm imp}=100$ ($\hbar/\tau_{\rm imp}=3$~meV), for example, its magnitude is $0.8\%$, $0.3\%$, and $0.9\%$ at $\mu=1.2$, $-1.2$, and $1.9$, respectively~\cite{SM}.

In thermoelectric measurements without the charge current, the electric field given by the Seebeck coefficient $S$ also drives the spin current through $\ssA$.
The coefficient is then
\begin{equation}
\aoA=\asA-\ssA S.
\label{open}
\end{equation}
At $\rho_{\rm in}=10\rho_0$, the ratio $\aoA/\sigma_{xx}$ reaches $3.2$~$\mu$V/K at $\mu=-1.2$ and $1.2$~$\mu$V/K at $\mu=1.9$.
At $\mu=1.2$, the two terms in Eq.~\eqref{open} largely cancel out due to the large $S\simeq-80$~$\mu$V/K, and the magnitude is limited to $0.5$~$\mu$V/K in the whole range.

\textit{Discussion and Summary---}
The predicted effects are identified as follows.
First, the spin current is perpendicular to the field for any bias direction in the basal plane, in contrast to the $d$-wave spin-splitter effect.
Second, it is reversed with the N\'eel vector and with the staggered rotation, unlike the conventional spin Hall effect and the extrinsic one in altermagnets~\cite{Sarkar2026}.
Third, $\ssA/\sigma_{xx}$ is proportional to $\tau_{\rm imp}T^2$ at low temperatures, where the impurity scattering dominates, and vanishes at $T\to0$, which is different from the known magnetic spin Hall effect due to SOC~\cite{Mook2020}.

% The spin current can be detected through the spin accumulation at the edges, e.g., by optical measurements~\cite{Kato2004}.

When the electrons exchange their spins with other degrees of freedom, e.g., with magnetic impurities whose moments are tilted from the N\'eel vector or with quasistatic magnetic fluctuations~\cite{Jiang2026b}, $N_\up$ and $N_\dn$ are not conserved separately.
The scattering then couples the opposite spins at the one-body level, and can give rise to $\ssA$ when it depends on the momentum~\cite{SM}.
The contribution of the impurities can remain at $T\to0$, and is distinguished from Eq.~\eqref{ee}.
The spin-independent electron-phonon scattering also contributes to the spin Nernst effect, since each spin sector is regarded as a ferroaxial metal~\cite{Kuwabara2026} and the contributions of the two sectors add up in the spin current.

Candidate materials are conducting altermagnets with the antiferroaxial order.
The antisymmetric part is allowed in a number of altermagnets in MAGNDATA~\cite{Gallego2016a,Gallego2016b}, including $d$-wave ones with the orthorhombic or lower symmetry, where it coexists with the symmetric part and is extracted from $\sigma^s_{xy}-\sigma^s_{yx}$~\cite{SM}.
Those with only the antisymmetric part, which are suitable for the detection, include a metal TbPt$_6$Al$_3$ (bulk $g$ wave) with the N\'eel temperature $T_{\rm N}=3.5$~K~\cite{Oishi2025}, and a magnetic semiconductor CuFeS$_2$ (planar $g$ wave) with $T_{\rm N}=823$~K, to which carriers can be doped~\cite{Tsujii2013,Tippireddy2022,SM}.
The antisymmetric spin current of magnons is also allowed by symmetry in antiferroaxial insulators such as KMnF$_3$ and $\alpha$-Fe$_2$O$_3$~\cite{Smejkal2022a}, in contrast to the spin-splitter~\cite{Cui2023,Gunnink2026} and Berry-curvature contributions, which are absent in bulk $g$-wave altermagnets without SOC~\cite{Rieger2026}.

To summarize, the linear spin current of the $g$- and $i$-wave antiferroaxial altermagnets without SOC is purely antisymmetric in the basal plane, is generated by the electron-electron scattering.
This work will widen the scope of the spin-charge conversion driven by altermagnetism.

\section*{acknowledgement}
The author thanks Atsuo Shitade, Rikuto Oiwa, Takuya Nomoto, Taiki Matsushita, and Alexander Mook for fruitful discussions at the early stage of this work.
This work is supported by Grant-in-Aid for Scientific Research from JSPS KAKENHI Grant
No.~JP23K13058,
No.~JP24K00581,
No.~JP25H02115,
and
JST PRESTO No.~JPMJPR269A.
The author acknowledges the AI supports from Claude (Fable 5.1) for the numerical calculations and from Claude (Fable 5.2) for the English writing and polishing.

\onecolumngrid
\vspace{4pt}\begin{center}\textbf{End Matter}\end{center}\vspace{2pt}
\twocolumngrid

\textit{Derivation of Eqs.~\eqref{colls}--\eqref{bound}---}
We derive the antisymmetric responses from the linearized Boltzmann equation.
Let $\lambda$ be the label of the electronic state, which comprises the band, momentum, and spin $s_\lambda$, and we set the volume to unity.
The deviation from the equilibrium distribution $f_\lambda$ is parametrized as $\delta f_\lambda=w_\lambda\phi_\lambda/T$ with $w_\lambda=f_\lambda(1-f_\lambda)$.
In the steady state, the driving by the external fields is balanced with the relaxation as
\begin{equation}
-w_\lambda\vv_\lambda\cdot\Bigl(e\bm{E}+\frac{\xi_\lambda}{T}\bm\nabla T\Bigr)=\sum_{\lambda'}\mathcal{P}_{\lambda\lambda'}\phi_{\lambda'}.
\label{boltz}
\end{equation}
The matrix element $\mathcal{P}_{\lambda\lambda'}$ represents how the deviation in the state $\lambda'$ relaxes the occupation of the state $\lambda$.
It consists of the scalar impurity and the electron-electron scatterings as
\begin{equation}
\mathcal{P}_{\lambda\lambda'}=\frac{w_\lambda}{\tau_{\rm imp}}\delta_{\lambda\lambda'}+\sum_cR_c\,\Delta n_{c\lambda}\,\Delta n_{c\lambda'}.
\label{pmat}
\end{equation}
Here, $\Delta n_{c\lambda}$ is the change in the occupation number of the state $\lambda$ due to the collision $c$, that is, $-1$ for the two initial states, $+1$ for the two final states, and $0$ otherwise.
The relaxation time in the first term is introduced for $\phi_\lambda$ odd under the spatial inversion, which the fields drive.
In the second term, the deviations $\phi_{\lambda'}$ make the collision $c$ and its reverse process imbalanced, and the resulting net rate $-R_c\sum_{\lambda'}\Delta n_{c\lambda'}\phi_{\lambda'}/T$ changes the occupation of the state $\lambda$ by $\Delta n_{c\lambda}$ per collision.
The two processes have the same rate $R_c$ in equilibrium owing to the detailed balance, and thus the matrix is symmetric, $\mathcal{P}_{\lambda\lambda'}=\mathcal{P}_{\lambda'\lambda}$.

The current is the sum of the quantity $a_\lambda$ carried by the electron in the state $\lambda$, and is written as
\begin{equation}
j^a_i=\sum_\lambda a_\lambda v^i_\lambda\,\delta f_\lambda=\frac1T\sum_\lambda(awv_i)_\lambda\,\phi_\lambda.
\label{cur}
\end{equation}
Here, we write the product as $(awv_i)_\lambda\equiv a_\lambda w_\lambda v^i_\lambda$, and have $a_\lambda=s_\lambda$ for the spin current and $a_\lambda=1$ for the particle current.
The left-hand side of Eq.~\eqref{boltz} is similarly proportional to $(bwv_j)_\lambda$, where $b_\lambda$ is the quantity coupled to the field, that is, $b_\lambda=1$ for the electric field and $b_\lambda=\xi_\lambda$ for the temperature gradient.
By solving Eq.~\eqref{boltz} for $\phi$ and substituting it into Eq.~\eqref{cur}, the response coefficients per volume are given by
\begin{equation}
L^{ab}_{ij}=\sum_{\lambda\lambda'}(a wv_i)_{\lambda}\,(\mathcal{P}^{-1})_{\lambda\lambda'}\,(b wv_j)_{\lambda'},
\label{lab}
\end{equation}
that is, the field drives the state $\lambda'$, the scattering transfers the deviation to the state $\lambda$, and the electron in the state $\lambda$ carries the current.
We have $\sigma^s_{ij}=(e^2/T)L^{ab}_{ij}$ for $(a,b)=(s,1)$ and $\alpha^s_{ij}=-(e/T^2)L^{ab}_{ij}$ for $(a,b)=(s,\xi)$, and obtain the inverse responses $\bar\sigma^s_{ij}$ and $\bar\alpha^s_{ij}$ by interchanging $a$ and $b$.
Owing to $\mathcal{P}_{\lambda\lambda'}=\mathcal{P}_{\lambda'\lambda}$, Eq.~\eqref{lab} satisfies $L^{ab}_{ij}=L^{ba}_{ji}$ (Onsager relation), which is reduced to Eq.~\eqref{ons} when $a$ and $b$ are the projections onto the spins $\sigma$ and $\sigma'$.
Note that the relation does not require the response to be symmetric in $i$ and $j$ unless $a=b$~\cite{Seemann2015,Grimmer2017,Kapustin2021}.

The antisymmetric part is accordingly given by the difference between $L^{ab}_{xy}$ and $L^{ba}_{xy}$.
For the spin Hall effect, we obtain
\begin{equation}
\ssA=\frac{e^2}{2T}\sum_{\lambda\lambda'}r^x_{\lambda}\,\mathcal{P}_{\lambda\lambda'}\,(s_{\lambda'}-s_{\lambda})\,r^y_{\lambda'},
\label{comm}
\end{equation}
with the mean free path $\bm{r}_\lambda=\sum_{\lambda'}(\mathcal{P}^{-1})_{\lambda\lambda'}w_{\lambda'}\vv_{\lambda'}$, which is $\tau_{\rm imp}\vv_\lambda$ in the absence of the collisions.
The factor $s_{\lambda'}-s_\lambda$ indicates that only the matrix elements between the opposite spins contribute.
Thus, the spin-conserving impurity scattering and the collisions between the same spins drop out, and the collisions between the opposite spins result in Eq.~\eqref{colls} with $\Delta_c\bm{r}^{\sigma}=\sum_{\lambda\in\sigma}\Delta n_{c\lambda}\bm{r}_\lambda$.
For the spin Nernst effect, the factor $s_{\lambda'}-s_\lambda$ and the prefactor are replaced with $\xi_\lambda s_{\lambda'}-s_\lambda\xi_{\lambda'}$ and $-e/2T^2$, respectively, at the leading order in the collisions, and we obtain Eq.~\eqref{coll} with $\Delta_c\bm{r}^h=\sum_\lambda\Delta n_{c\lambda}\xi_\lambda\bm{r}_\lambda$.
The replaced factor is finite even between the same spins if their energies are different, and hence another effect such as phonon scattering also contributes to $\asA$ as in the case of the ferroaxial Nernst effect~\cite{Kaganov1979,Kuwabara2026}.
The correction of higher order is included in Figs.~\ref{fig:rec} and \ref{fig:mag}, where Eq.~\eqref{boltz} is solved numerically without expanding $\mathcal{P}^{-1}$ in the collisions.

The rate $R_c$ is obtained from Fermi's golden rule.
When we sum over $\kk_1$, $\kk_2$, and $\qq$ independently, both a collision and its reverse process are included, and the rate for the on-site repulsion is halved as $R_c=\pi U^2\bigl(\sum_lu_{1l}u_{2l}u_{3l}u_{4l}\bigr)^2f_1f_2(1-f_3)(1-f_4)\delta(\xi_3+\xi_4-\xi_1-\xi_2)$, where the subscripts $1,2$ and $3,4$ denote the initial and final states, respectively, and $u_{nl}$ is the real amplitude of the Bloch state $n$ on the sublattice $l$.

Finally, let us derive the bound~\eqref{bound}.
We apply the electric field $E$ along the $y$ axis and the field $E^s$ acting oppositely on the two spins along the $x$ axis.
The left-hand side of Eq.~\eqref{boltz} is then $F_\lambda=-ew_\lambda(v^y_\lambda E+s_\lambda v^x_\lambda E^s)$, and the dissipation is written as
\begin{equation}
j_yE+j^s_xE^s=\frac1T\sum_{\lambda\lambda'}F_\lambda\,(\mathcal{P}^{-1})_{\lambda\lambda'}F_{\lambda'}.
\label{joule}
\end{equation}
Let $\mathcal{P}_0$ and $\mathcal{P}_{ee}$ be the first and second terms of Eq.~\eqref{pmat}, respectively.
The matrix $\mathcal{P}_{ee}$ is nonnegative, since we have $\sum_{\lambda\lambda'}\phi_\lambda(\mathcal{P}_{ee})_{\lambda\lambda'}\phi_{\lambda'}=\sum_cR_c(\sum_\lambda\Delta n_{c\lambda}\phi_\lambda)^2\geq0$ for any $\phi$.
For a given $\phi$, the two scattering processes contribute additively to the entropy production, whereas $\phi$ itself is determined by both of them.
From the identity
\begin{equation}
\mathcal{P}^{-1}-\mathcal{P}_0^{-1}=-\mathcal{P}^{-1}\bigl(\mathcal{P}_{ee}+\mathcal{P}_{ee}\mathcal{P}_0^{-1}\mathcal{P}_{ee}\bigr)\mathcal{P}^{-1},
\end{equation}
we find that the collisions reduce Eq.~\eqref{joule} for arbitrary $E$ and $E^s$ due to the nonnegativity of terms in the parenthesis.
Although each collision produces entropy, the collisions reduce the total dissipation under the fixed fields, similarly to the Joule heat under a fixed voltage, which decreases as the resistance increases.
The change of the dissipation is given by
\begin{equation}
\Delta\sigma_{xx}E^2+2\ssA EE^s+\Delta\sigma^{ss}_{xx}(E^s)^2\leq0.
\end{equation}
Here, the spin Hall effect and its inverse equally contribute to the second term owing to the Onsager relation, and $\ssA$ vanishes without the collisions.
The inequality holds for arbitrary $E$ and $E^s$ only if Eq.~\eqref{bound} is satisfied.

\begin{thebibliography}{95}%
\makeatletter
\providecommand \@ifxundefined [1]{%
 \@ifx{#1\undefined}
}%
\providecommand \@ifnum [1]{%
 \ifnum #1\expandafter \@firstoftwo
 \else \expandafter \@secondoftwo
 \fi
}%
\providecommand \@ifx [1]{%
 \ifx #1\expandafter \@firstoftwo
 \else \expandafter \@secondoftwo
 \fi
}%
\providecommand \natexlab [1]{#1}%
\providecommand \enquote  [1]{``#1''}%
\providecommand \bibnamefont  [1]{#1}%
\providecommand \bibfnamefont [1]{#1}%
\providecommand \citenamefont [1]{#1}%
\providecommand \href@noop [0]{\@secondoftwo}%
\providecommand \href [0]{\begingroup \@sanitize@url \@href}%
\providecommand \@href[1]{\@@startlink{#1}\@@href}%
\providecommand \@@href[1]{\endgroup#1\@@endlink}%
\providecommand \@sanitize@url [0]{\catcode `\\12\catcode `\$12\catcode `\&12\catcode `\#12\catcode `\^12\catcode `\_12\catcode `\%12\relax}%
\providecommand \@@startlink[1]{}%
\providecommand \@@endlink[0]{}%
\providecommand \url  [0]{\begingroup\@sanitize@url \@url }%
\providecommand \@url [1]{\endgroup\@href {#1}{\urlprefix }}%
\providecommand \urlprefix  [0]{URL }%
\providecommand \Eprint [0]{\href }%
\providecommand \doibase [0]{https://doi.org/}%
\providecommand \selectlanguage [0]{\@gobble}%
\providecommand \bibinfo  [0]{\@secondoftwo}%
\providecommand \bibfield  [0]{\@secondoftwo}%
\providecommand \translation [1]{[#1]}%
\providecommand \BibitemOpen [0]{}%
\providecommand \bibitemStop [0]{}%
\providecommand \bibitemNoStop [0]{.\EOS\space}%
\providecommand \EOS [0]{\spacefactor3000\relax}%
\providecommand \BibitemShut  [1]{\csname bibitem#1\endcsname}%
\let\auto@bib@innerbib\@empty
%</preamble>
\bibitem [{\citenamefont {{\v{S}}mejkal}\ \emph {et~al.}(2022{\natexlab{a}})\citenamefont {{\v{S}}mejkal}, \citenamefont {Sinova},\ and\ \citenamefont {Jungwirth}}]{Smejkal2022a}%
  \BibitemOpen
  \bibfield  {author} {\bibinfo {author} {\bibfnamefont {L.}~\bibnamefont {{\v{S}}mejkal}}, \bibinfo {author} {\bibfnamefont {J.}~\bibnamefont {Sinova}},\ and\ \bibinfo {author} {\bibfnamefont {T.}~\bibnamefont {Jungwirth}},\ }\bibfield  {title} {\bibinfo {title} {Beyond conventional ferromagnetism and antiferromagnetism: A phase with nonrelativistic spin and crystal rotation symmetry},\ }\href {https://doi.org/10.1103/PhysRevX.12.031042} {\bibfield  {journal} {\bibinfo  {journal} {Phys. Rev. X}\ }\textbf {\bibinfo {volume} {12}},\ \bibinfo {pages} {031042} (\bibinfo {year} {2022}{\natexlab{a}})}\BibitemShut {NoStop}%
\bibitem [{\citenamefont {{\v{S}}mejkal}\ \emph {et~al.}(2022{\natexlab{b}})\citenamefont {{\v{S}}mejkal}, \citenamefont {Sinova},\ and\ \citenamefont {Jungwirth}}]{Smejkal2022b}%
  \BibitemOpen
  \bibfield  {author} {\bibinfo {author} {\bibfnamefont {L.}~\bibnamefont {{\v{S}}mejkal}}, \bibinfo {author} {\bibfnamefont {J.}~\bibnamefont {Sinova}},\ and\ \bibinfo {author} {\bibfnamefont {T.}~\bibnamefont {Jungwirth}},\ }\bibfield  {title} {\bibinfo {title} {Emerging research landscape of altermagnetism},\ }\href {https://doi.org/10.1103/PhysRevX.12.040501} {\bibfield  {journal} {\bibinfo  {journal} {Phys. Rev. X}\ }\textbf {\bibinfo {volume} {12}},\ \bibinfo {pages} {040501} (\bibinfo {year} {2022}{\natexlab{b}})}\BibitemShut {NoStop}%
\bibitem [{\citenamefont {Jungwirth}\ \emph {et~al.}(2026)\citenamefont {Jungwirth}, \citenamefont {Sinova}, \citenamefont {Fernandes}, \citenamefont {Liu}, \citenamefont {Watanabe}, \citenamefont {Murakami}, \citenamefont {Nakatsuji},\ and\ \citenamefont {{\v{S}}mejkal}}]{Jungwirth2026}%
  \BibitemOpen
  \bibfield  {author} {\bibinfo {author} {\bibfnamefont {T.}~\bibnamefont {Jungwirth}}, \bibinfo {author} {\bibfnamefont {J.}~\bibnamefont {Sinova}}, \bibinfo {author} {\bibfnamefont {R.~M.}\ \bibnamefont {Fernandes}}, \bibinfo {author} {\bibfnamefont {Q.}~\bibnamefont {Liu}}, \bibinfo {author} {\bibfnamefont {H.}~\bibnamefont {Watanabe}}, \bibinfo {author} {\bibfnamefont {S.}~\bibnamefont {Murakami}}, \bibinfo {author} {\bibfnamefont {S.}~\bibnamefont {Nakatsuji}},\ and\ \bibinfo {author} {\bibfnamefont {L.}~\bibnamefont {{\v{S}}mejkal}},\ }\bibfield  {title} {\bibinfo {title} {Symmetry, microscopy and spectroscopy signatures of altermagnetism},\ }\href {https://doi.org/10.1038/s41586-025-09883-2} {\bibfield  {journal} {\bibinfo  {journal} {Nature (London)}\ }\textbf {\bibinfo {volume} {649}},\ \bibinfo {pages} {837} (\bibinfo {year} {2026})}\BibitemShut {NoStop}%
\bibitem [{\citenamefont {Wu}\ \emph {et~al.}(2007)\citenamefont {Wu}, \citenamefont {Sun}, \citenamefont {Fradkin},\ and\ \citenamefont {Zhang}}]{Wu2007}%
  \BibitemOpen
  \bibfield  {author} {\bibinfo {author} {\bibfnamefont {C.}~\bibnamefont {Wu}}, \bibinfo {author} {\bibfnamefont {K.}~\bibnamefont {Sun}}, \bibinfo {author} {\bibfnamefont {E.}~\bibnamefont {Fradkin}},\ and\ \bibinfo {author} {\bibfnamefont {S.-C.}\ \bibnamefont {Zhang}},\ }\bibfield  {title} {\bibinfo {title} {{Fermi} liquid instabilities in the spin channel},\ }\href {https://doi.org/10.1103/PhysRevB.75.115103} {\bibfield  {journal} {\bibinfo  {journal} {Phys. Rev. B}\ }\textbf {\bibinfo {volume} {75}},\ \bibinfo {pages} {115103} (\bibinfo {year} {2007})}\BibitemShut {NoStop}%
\bibitem [{\citenamefont {Naka}\ \emph {et~al.}(2019)\citenamefont {Naka}, \citenamefont {Hayami}, \citenamefont {Kusunose}, \citenamefont {Yanagi}, \citenamefont {Motome},\ and\ \citenamefont {Seo}}]{Naka2019}%
  \BibitemOpen
  \bibfield  {author} {\bibinfo {author} {\bibfnamefont {M.}~\bibnamefont {Naka}}, \bibinfo {author} {\bibfnamefont {S.}~\bibnamefont {Hayami}}, \bibinfo {author} {\bibfnamefont {H.}~\bibnamefont {Kusunose}}, \bibinfo {author} {\bibfnamefont {Y.}~\bibnamefont {Yanagi}}, \bibinfo {author} {\bibfnamefont {Y.}~\bibnamefont {Motome}},\ and\ \bibinfo {author} {\bibfnamefont {H.}~\bibnamefont {Seo}},\ }\bibfield  {title} {\bibinfo {title} {Spin current generation in organic antiferromagnets},\ }\href {https://doi.org/10.1038/s41467-019-12229-y} {\bibfield  {journal} {\bibinfo  {journal} {Nat. Commun.}\ }\textbf {\bibinfo {volume} {10}},\ \bibinfo {pages} {4305} (\bibinfo {year} {2019})}\BibitemShut {NoStop}%
\bibitem [{\citenamefont {Gonz{\'a}lez-Hern{\'a}ndez}\ \emph {et~al.}(2021)\citenamefont {Gonz{\'a}lez-Hern{\'a}ndez}, \citenamefont {{\v{S}}mejkal}, \citenamefont {V{\'y}born{\'y}}, \citenamefont {Yahagi}, \citenamefont {Sinova}, \citenamefont {Jungwirth},\ and\ \citenamefont {{\v{Z}}elezn{\'y}}}]{GonzalezHernandez2021}%
  \BibitemOpen
  \bibfield  {author} {\bibinfo {author} {\bibfnamefont {R.}~\bibnamefont {Gonz{\'a}lez-Hern{\'a}ndez}}, \bibinfo {author} {\bibfnamefont {L.}~\bibnamefont {{\v{S}}mejkal}}, \bibinfo {author} {\bibfnamefont {K.}~\bibnamefont {V{\'y}born{\'y}}}, \bibinfo {author} {\bibfnamefont {Y.}~\bibnamefont {Yahagi}}, \bibinfo {author} {\bibfnamefont {J.}~\bibnamefont {Sinova}}, \bibinfo {author} {\bibfnamefont {T.}~\bibnamefont {Jungwirth}},\ and\ \bibinfo {author} {\bibfnamefont {J.}~\bibnamefont {{\v{Z}}elezn{\'y}}},\ }\bibfield  {title} {\bibinfo {title} {Efficient electrical spin splitter based on nonrelativistic collinear antiferromagnetism},\ }\href {https://doi.org/10.1103/PhysRevLett.126.127701} {\bibfield  {journal} {\bibinfo  {journal} {Phys. Rev. Lett.}\ }\textbf {\bibinfo {volume} {126}},\ \bibinfo {pages} {127701} (\bibinfo {year} {2021})}\BibitemShut {NoStop}%
\bibitem [{\citenamefont {Ma}\ \emph {et~al.}(2021)\citenamefont {Ma}, \citenamefont {Hu}, \citenamefont {Li}, \citenamefont {Liu}, \citenamefont {Yao}, \citenamefont {Jia},\ and\ \citenamefont {Liu}}]{Ma2021mu}%
  \BibitemOpen
  \bibfield  {author} {\bibinfo {author} {\bibfnamefont {H.-Y.}\ \bibnamefont {Ma}}, \bibinfo {author} {\bibfnamefont {M.}~\bibnamefont {Hu}}, \bibinfo {author} {\bibfnamefont {N.}~\bibnamefont {Li}}, \bibinfo {author} {\bibfnamefont {J.}~\bibnamefont {Liu}}, \bibinfo {author} {\bibfnamefont {W.}~\bibnamefont {Yao}}, \bibinfo {author} {\bibfnamefont {J.-F.}\ \bibnamefont {Jia}},\ and\ \bibinfo {author} {\bibfnamefont {J.}~\bibnamefont {Liu}},\ }\bibfield  {title} {\bibinfo {title} {Multifunctional antiferromagnetic materials with giant piezomagnetism and noncollinear spin current},\ }\href {https://doi.org/10.1038/s41467-021-23127-7} {\bibfield  {journal} {\bibinfo  {journal} {Nat. Commun.}\ }\textbf {\bibinfo {volume} {12}},\ \bibinfo {pages} {2846} (\bibinfo {year} {2021})}\BibitemShut {NoStop}%
\bibitem [{\citenamefont {Yi}\ \emph {et~al.}(2025)\citenamefont {Yi}, \citenamefont {Mao}, \citenamefont {Lu},\ and\ \citenamefont {Sun}}]{Yi2025}%
  \BibitemOpen
  \bibfield  {author} {\bibinfo {author} {\bibfnamefont {X.-J.}\ \bibnamefont {Yi}}, \bibinfo {author} {\bibfnamefont {Y.}~\bibnamefont {Mao}}, \bibinfo {author} {\bibfnamefont {X.}~\bibnamefont {Lu}},\ and\ \bibinfo {author} {\bibfnamefont {Q.-F.}\ \bibnamefont {Sun}},\ }\bibfield  {title} {\bibinfo {title} {Spin splitting {Nernst} effect in altermagnets},\ }\href {https://doi.org/10.1103/PhysRevB.111.035423} {\bibfield  {journal} {\bibinfo  {journal} {Phys. Rev. B}\ }\textbf {\bibinfo {volume} {111}},\ \bibinfo {pages} {035423} (\bibinfo {year} {2025})}\BibitemShut {NoStop}%
\bibitem [{\citenamefont {{\v{Z}}elezn{\'y}}\ \emph {et~al.}(2017)\citenamefont {{\v{Z}}elezn{\'y}}, \citenamefont {Zhang}, \citenamefont {Felser},\ and\ \citenamefont {Yan}}]{Zelezny2017}%
  \BibitemOpen
  \bibfield  {author} {\bibinfo {author} {\bibfnamefont {J.}~\bibnamefont {{\v{Z}}elezn{\'y}}}, \bibinfo {author} {\bibfnamefont {Y.}~\bibnamefont {Zhang}}, \bibinfo {author} {\bibfnamefont {C.}~\bibnamefont {Felser}},\ and\ \bibinfo {author} {\bibfnamefont {B.}~\bibnamefont {Yan}},\ }\bibfield  {title} {\bibinfo {title} {Spin-polarized current in noncollinear antiferromagnets},\ }\href {https://doi.org/10.1103/PhysRevLett.119.187204} {\bibfield  {journal} {\bibinfo  {journal} {Phys. Rev. Lett.}\ }\textbf {\bibinfo {volume} {119}},\ \bibinfo {pages} {187204} (\bibinfo {year} {2017})}\BibitemShut {NoStop}%
\bibitem [{\citenamefont {Mencos}\ \emph {et~al.}(2026)\citenamefont {Mencos}, \citenamefont {Badura}, \citenamefont {Dolan}, \citenamefont {Beckert}, \citenamefont {Gonz{\'a}lez-Hern{\'a}ndez}, \citenamefont {Sigales}, \citenamefont {Kokkeler}, \citenamefont {Kounta}, \citenamefont {Petit}, \citenamefont {Guillemard}, \citenamefont {Hellenes}, \citenamefont {Campos}, \citenamefont {Rial}, \citenamefont {Kriegner}, \citenamefont {Baltz}, \citenamefont {Hueso}, \citenamefont {Sinova}, \citenamefont {Bergeret}, \citenamefont {Gomonay}, \citenamefont {Jungwirth}, \citenamefont {{\v{S}}mejkal}, \citenamefont {Michez}, \citenamefont {Reichlova},\ and\ \citenamefont {Casanova}}]{Mencos2026}%
  \BibitemOpen
  \bibfield  {author} {\bibinfo {author} {\bibfnamefont {J.}~\bibnamefont {Mencos}}, \bibinfo {author} {\bibfnamefont {A.}~\bibnamefont {Badura}}, \bibinfo {author} {\bibfnamefont {E.}~\bibnamefont {Dolan}}, \bibinfo {author} {\bibfnamefont {S.}~\bibnamefont {Beckert}}, \bibinfo {author} {\bibfnamefont {R.}~\bibnamefont {Gonz{\'a}lez-Hern{\'a}ndez}}, \bibinfo {author} {\bibfnamefont {N.}~\bibnamefont {Sigales}}, \bibinfo {author} {\bibfnamefont {T.}~\bibnamefont {Kokkeler}}, \bibinfo {author} {\bibfnamefont {I.}~\bibnamefont {Kounta}}, \bibinfo {author} {\bibfnamefont {M.}~\bibnamefont {Petit}}, \bibinfo {author} {\bibfnamefont {C.}~\bibnamefont {Guillemard}}, \bibinfo {author} {\bibfnamefont {A.~B.}\ \bibnamefont {Hellenes}}, \bibinfo {author} {\bibfnamefont {W.}~\bibnamefont {Campos}}, \bibinfo {author} {\bibfnamefont {J.}~\bibnamefont {Rial}}, \bibinfo {author} {\bibfnamefont {D.}~\bibnamefont {Kriegner}}, \bibinfo {author} {\bibfnamefont {V.}~\bibnamefont {Baltz}}, \bibinfo {author} {\bibfnamefont {L.~E.}\ \bibnamefont {Hueso}}, \bibinfo {author} {\bibfnamefont {J.}~\bibnamefont {Sinova}}, \bibinfo {author} {\bibfnamefont {F.~S.}\ \bibnamefont {Bergeret}}, \bibinfo {author} {\bibfnamefont {O.}~\bibnamefont {Gomonay}}, \bibinfo {author} {\bibfnamefont {T.}~\bibnamefont {Jungwirth}}, \bibinfo {author} {\bibfnamefont {L.}~\bibnamefont {{\v{S}}mejkal}}, \bibinfo {author} {\bibfnamefont {L.}~\bibnamefont {Michez}}, \bibinfo {author} {\bibfnamefont {H.}~\bibnamefont {Reichlova}},\ and\ \bibinfo {author} {\bibfnamefont {F.}~\bibnamefont {Casanova}},\ }\bibfield  {title} {\bibinfo {title} {Time-reversal-symmetry-breaking spin injection from a compensated magnet},\ }\href {https://doi.org/10.1038/s41586-026-11227-7} {\bibfield  {journal} {\bibinfo  {journal} {Nature (London)}\ }\textbf {\bibinfo {volume} {659}},\ \bibinfo {pages} {69} (\bibinfo {year} {2026})}\BibitemShut {NoStop}%
\bibitem [{\citenamefont {Bose}\ \emph {et~al.}(2022)\citenamefont {Bose}, \citenamefont {Schreiber}, \citenamefont {Jain}, \citenamefont {Shao}, \citenamefont {Nair}, \citenamefont {Sun}, \citenamefont {Zhang}, \citenamefont {Muller}, \citenamefont {Tsymbal}, \citenamefont {Schlom},\ and\ \citenamefont {Ralph}}]{Bose2022}%
  \BibitemOpen
  \bibfield  {author} {\bibinfo {author} {\bibfnamefont {A.}~\bibnamefont {Bose}}, \bibinfo {author} {\bibfnamefont {N.~J.}\ \bibnamefont {Schreiber}}, \bibinfo {author} {\bibfnamefont {R.}~\bibnamefont {Jain}}, \bibinfo {author} {\bibfnamefont {D.-F.}\ \bibnamefont {Shao}}, \bibinfo {author} {\bibfnamefont {H.~P.}\ \bibnamefont {Nair}}, \bibinfo {author} {\bibfnamefont {J.}~\bibnamefont {Sun}}, \bibinfo {author} {\bibfnamefont {X.~S.}\ \bibnamefont {Zhang}}, \bibinfo {author} {\bibfnamefont {D.~A.}\ \bibnamefont {Muller}}, \bibinfo {author} {\bibfnamefont {E.~Y.}\ \bibnamefont {Tsymbal}}, \bibinfo {author} {\bibfnamefont {D.~G.}\ \bibnamefont {Schlom}},\ and\ \bibinfo {author} {\bibfnamefont {D.~C.}\ \bibnamefont {Ralph}},\ }\bibfield  {title} {\bibinfo {title} {Tilted spin current generated by the collinear antiferromagnet ruthenium dioxide},\ }\href {https://doi.org/10.1038/s41928-022-00744-8} {\bibfield  {journal} {\bibinfo  {journal} {Nat. Electron.}\ }\textbf {\bibinfo {volume} {5}},\ \bibinfo {pages} {267} (\bibinfo {year} {2022})}\BibitemShut {NoStop}%
\bibitem [{\citenamefont {Bai}\ \emph {et~al.}(2022)\citenamefont {Bai}, \citenamefont {Han}, \citenamefont {Feng}, \citenamefont {Zhou}, \citenamefont {Su}, \citenamefont {Wang}, \citenamefont {Liao}, \citenamefont {Zhu}, \citenamefont {Chen}, \citenamefont {Pan}, \citenamefont {Fan},\ and\ \citenamefont {Song}}]{Bai2022}%
  \BibitemOpen
  \bibfield  {author} {\bibinfo {author} {\bibfnamefont {H.}~\bibnamefont {Bai}}, \bibinfo {author} {\bibfnamefont {L.}~\bibnamefont {Han}}, \bibinfo {author} {\bibfnamefont {X.~Y.}\ \bibnamefont {Feng}}, \bibinfo {author} {\bibfnamefont {Y.~J.}\ \bibnamefont {Zhou}}, \bibinfo {author} {\bibfnamefont {R.~X.}\ \bibnamefont {Su}}, \bibinfo {author} {\bibfnamefont {Q.}~\bibnamefont {Wang}}, \bibinfo {author} {\bibfnamefont {L.~Y.}\ \bibnamefont {Liao}}, \bibinfo {author} {\bibfnamefont {W.~X.}\ \bibnamefont {Zhu}}, \bibinfo {author} {\bibfnamefont {X.~Z.}\ \bibnamefont {Chen}}, \bibinfo {author} {\bibfnamefont {F.}~\bibnamefont {Pan}}, \bibinfo {author} {\bibfnamefont {X.~L.}\ \bibnamefont {Fan}},\ and\ \bibinfo {author} {\bibfnamefont {C.}~\bibnamefont {Song}},\ }\bibfield  {title} {\bibinfo {title} {Observation of spin splitting torque in a collinear antiferromagnet {RuO$_2$}},\ }\href {https://doi.org/10.1103/PhysRevLett.128.197202} {\bibfield  {journal} {\bibinfo  {journal} {Phys. Rev. Lett.}\ }\textbf {\bibinfo {volume} {128}},\ \bibinfo {pages} {197202} (\bibinfo {year} {2022})}\BibitemShut {NoStop}%
\bibitem [{\citenamefont {Karube}\ \emph {et~al.}(2022)\citenamefont {Karube}, \citenamefont {Tanaka}, \citenamefont {Sugawara}, \citenamefont {Kadoguchi}, \citenamefont {Kohda},\ and\ \citenamefont {Nitta}}]{Karube2022}%
  \BibitemOpen
  \bibfield  {author} {\bibinfo {author} {\bibfnamefont {S.}~\bibnamefont {Karube}}, \bibinfo {author} {\bibfnamefont {T.}~\bibnamefont {Tanaka}}, \bibinfo {author} {\bibfnamefont {D.}~\bibnamefont {Sugawara}}, \bibinfo {author} {\bibfnamefont {N.}~\bibnamefont {Kadoguchi}}, \bibinfo {author} {\bibfnamefont {M.}~\bibnamefont {Kohda}},\ and\ \bibinfo {author} {\bibfnamefont {J.}~\bibnamefont {Nitta}},\ }\bibfield  {title} {\bibinfo {title} {Observation of spin-splitter torque in collinear antiferromagnetic {RuO$_2$}},\ }\href {https://doi.org/10.1103/PhysRevLett.129.137201} {\bibfield  {journal} {\bibinfo  {journal} {Phys. Rev. Lett.}\ }\textbf {\bibinfo {volume} {129}},\ \bibinfo {pages} {137201} (\bibinfo {year} {2022})}\BibitemShut {NoStop}%
\bibitem [{\citenamefont {Hiraishi}\ \emph {et~al.}(2024)\citenamefont {Hiraishi}, \citenamefont {Okabe}, \citenamefont {Koda}, \citenamefont {Kadono}, \citenamefont {Muroi}, \citenamefont {Hirai},\ and\ \citenamefont {Hiroi}}]{Hiraishi2024}%
  \BibitemOpen
  \bibfield  {author} {\bibinfo {author} {\bibfnamefont {M.}~\bibnamefont {Hiraishi}}, \bibinfo {author} {\bibfnamefont {H.}~\bibnamefont {Okabe}}, \bibinfo {author} {\bibfnamefont {A.}~\bibnamefont {Koda}}, \bibinfo {author} {\bibfnamefont {R.}~\bibnamefont {Kadono}}, \bibinfo {author} {\bibfnamefont {T.}~\bibnamefont {Muroi}}, \bibinfo {author} {\bibfnamefont {D.}~\bibnamefont {Hirai}},\ and\ \bibinfo {author} {\bibfnamefont {Z.}~\bibnamefont {Hiroi}},\ }\bibfield  {title} {\bibinfo {title} {Nonmagnetic ground state in {RuO$_2$} revealed by muon spin rotation},\ }\href {https://doi.org/10.1103/PhysRevLett.132.166702} {\bibfield  {journal} {\bibinfo  {journal} {Phys. Rev. Lett.}\ }\textbf {\bibinfo {volume} {132}},\ \bibinfo {pages} {166702} (\bibinfo {year} {2024})}\BibitemShut {NoStop}%
\bibitem [{\citenamefont {Ke{\ss}ler}\ \emph {et~al.}(2024)\citenamefont {Ke{\ss}ler}, \citenamefont {Garcia-Gassull}, \citenamefont {Suter}, \citenamefont {Prokscha}, \citenamefont {Salman}, \citenamefont {Khalyavin}, \citenamefont {Manuel}, \citenamefont {Orlandi}, \citenamefont {Mazin}, \citenamefont {Valent{\'\i}},\ and\ \citenamefont {Moser}}]{Kessler2024}%
  \BibitemOpen
  \bibfield  {author} {\bibinfo {author} {\bibfnamefont {P.}~\bibnamefont {Ke{\ss}ler}}, \bibinfo {author} {\bibfnamefont {L.}~\bibnamefont {Garcia-Gassull}}, \bibinfo {author} {\bibfnamefont {A.}~\bibnamefont {Suter}}, \bibinfo {author} {\bibfnamefont {T.}~\bibnamefont {Prokscha}}, \bibinfo {author} {\bibfnamefont {Z.}~\bibnamefont {Salman}}, \bibinfo {author} {\bibfnamefont {D.}~\bibnamefont {Khalyavin}}, \bibinfo {author} {\bibfnamefont {P.}~\bibnamefont {Manuel}}, \bibinfo {author} {\bibfnamefont {F.}~\bibnamefont {Orlandi}}, \bibinfo {author} {\bibfnamefont {I.~I.}\ \bibnamefont {Mazin}}, \bibinfo {author} {\bibfnamefont {R.}~\bibnamefont {Valent{\'\i}}},\ and\ \bibinfo {author} {\bibfnamefont {S.}~\bibnamefont {Moser}},\ }\bibfield  {title} {\bibinfo {title} {Absence of magnetic order in {RuO$_2$}: insights from {$\mu$SR} spectroscopy and neutron diffraction},\ }\href {https://doi.org/10.1038/s44306-024-00055-y} {\bibfield  {journal} {\bibinfo  {journal} {npj Spintronics}\ }\textbf {\bibinfo {volume} {2}},\ \bibinfo {pages} {50} (\bibinfo {year} {2024})}\BibitemShut {NoStop}%
\bibitem [{\citenamefont {Ezawa}(2025)}]{Ezawa2025}%
  \BibitemOpen
  \bibfield  {author} {\bibinfo {author} {\bibfnamefont {M.}~\bibnamefont {Ezawa}},\ }\bibfield  {title} {\bibinfo {title} {Third-order and fifth-order nonlinear spin-current generation in $g$-wave and $i$-wave altermagnets and perfectly nonreciprocal spin current in $f$-wave magnets},\ }\href {https://doi.org/10.1103/PhysRevB.111.125420} {\bibfield  {journal} {\bibinfo  {journal} {Phys. Rev. B}\ }\textbf {\bibinfo {volume} {111}},\ \bibinfo {pages} {125420} (\bibinfo {year} {2025})}\BibitemShut {NoStop}%
\bibitem [{\citenamefont {Belashchenko}(2025)}]{Belashchenko2025}%
  \BibitemOpen
  \bibfield  {author} {\bibinfo {author} {\bibfnamefont {K.~D.}\ \bibnamefont {Belashchenko}},\ }\bibfield  {title} {\bibinfo {title} {Giant strain-induced spin splitting effect in {MnTe}, a $g$-wave altermagnetic semiconductor},\ }\href {https://doi.org/10.1103/PhysRevLett.134.086701} {\bibfield  {journal} {\bibinfo  {journal} {Phys. Rev. Lett.}\ }\textbf {\bibinfo {volume} {134}},\ \bibinfo {pages} {086701} (\bibinfo {year} {2025})}\BibitemShut {NoStop}%
\bibitem [{\citenamefont {Karetta}\ \emph {et~al.}(2025)\citenamefont {Karetta}, \citenamefont {Verbeek}, \citenamefont {Jaeschke-Ubiergo}, \citenamefont {{\v{S}}mejkal},\ and\ \citenamefont {Sinova}}]{Karetta2025}%
  \BibitemOpen
  \bibfield  {author} {\bibinfo {author} {\bibfnamefont {B.}~\bibnamefont {Karetta}}, \bibinfo {author} {\bibfnamefont {X.~H.}\ \bibnamefont {Verbeek}}, \bibinfo {author} {\bibfnamefont {R.}~\bibnamefont {Jaeschke-Ubiergo}}, \bibinfo {author} {\bibfnamefont {L.}~\bibnamefont {{\v{S}}mejkal}},\ and\ \bibinfo {author} {\bibfnamefont {J.}~\bibnamefont {Sinova}},\ }\bibfield  {title} {\bibinfo {title} {Strain-controlled $g$- to $d$-wave transition in altermagnetic {CrSb}},\ }\href {https://doi.org/10.1103/pbbr-hwz4} {\bibfield  {journal} {\bibinfo  {journal} {Phys. Rev. B}\ }\textbf {\bibinfo {volume} {112}},\ \bibinfo {pages} {094454} (\bibinfo {year} {2025})}\BibitemShut {NoStop}%
\bibitem [{\citenamefont {Song}\ \emph {et~al.}(2026)\citenamefont {Song}, \citenamefont {Chu}, \citenamefont {Cheng}, \citenamefont {Fu}, \citenamefont {Han}, \citenamefont {Liang}, \citenamefont {Su}, \citenamefont {Dai}, \citenamefont {Cao}, \citenamefont {Du}, \citenamefont {Pan},\ and\ \citenamefont {Liu}}]{Song2026}%
  \BibitemOpen
  \bibfield  {author} {\bibinfo {author} {\bibfnamefont {C.}~\bibnamefont {Song}}, \bibinfo {author} {\bibfnamefont {R.}~\bibnamefont {Chu}}, \bibinfo {author} {\bibfnamefont {X.}~\bibnamefont {Cheng}}, \bibinfo {author} {\bibfnamefont {X.}~\bibnamefont {Fu}}, \bibinfo {author} {\bibfnamefont {L.}~\bibnamefont {Han}}, \bibinfo {author} {\bibfnamefont {S.}~\bibnamefont {Liang}}, \bibinfo {author} {\bibfnamefont {Y.}~\bibnamefont {Su}}, \bibinfo {author} {\bibfnamefont {J.}~\bibnamefont {Dai}}, \bibinfo {author} {\bibfnamefont {Y.}~\bibnamefont {Cao}}, \bibinfo {author} {\bibfnamefont {W.}~\bibnamefont {Du}}, \bibinfo {author} {\bibfnamefont {F.}~\bibnamefont {Pan}},\ and\ \bibinfo {author} {\bibfnamefont {J.}~\bibnamefont {Liu}},\ }\href {https://doi.org/10.21203/rs.3.rs-8852675/v1} {\bibinfo {title} {Observation of spin-splitting torque in altermagnets {CrSb}}},\ \bibinfo {howpublished} {Research Square preprint} (\bibinfo {year} {2026})\BibitemShut {NoStop}%
\bibitem [{\citenamefont {Watanabe}\ \emph {et~al.}(2024)\citenamefont {Watanabe}, \citenamefont {Shinohara}, \citenamefont {Nomoto}, \citenamefont {Togo},\ and\ \citenamefont {Arita}}]{Watanabe2024}%
  \BibitemOpen
  \bibfield  {author} {\bibinfo {author} {\bibfnamefont {H.}~\bibnamefont {Watanabe}}, \bibinfo {author} {\bibfnamefont {K.}~\bibnamefont {Shinohara}}, \bibinfo {author} {\bibfnamefont {T.}~\bibnamefont {Nomoto}}, \bibinfo {author} {\bibfnamefont {A.}~\bibnamefont {Togo}},\ and\ \bibinfo {author} {\bibfnamefont {R.}~\bibnamefont {Arita}},\ }\bibfield  {title} {\bibinfo {title} {Symmetry analysis with spin crystallographic groups: Disentangling effects free of spin-orbit coupling in emergent electromagnetism},\ }\href {https://doi.org/10.1103/PhysRevB.109.094438} {\bibfield  {journal} {\bibinfo  {journal} {Phys. Rev. B}\ }\textbf {\bibinfo {volume} {109}},\ \bibinfo {pages} {094438} (\bibinfo {year} {2024})}\BibitemShut {NoStop}%
\bibitem [{\citenamefont {Hlinka}\ \emph {et~al.}(2016)\citenamefont {Hlinka}, \citenamefont {Privratska}, \citenamefont {Ondrejkovic},\ and\ \citenamefont {Janovec}}]{Hlinka2016}%
  \BibitemOpen
  \bibfield  {author} {\bibinfo {author} {\bibfnamefont {J.}~\bibnamefont {Hlinka}}, \bibinfo {author} {\bibfnamefont {J.}~\bibnamefont {Privratska}}, \bibinfo {author} {\bibfnamefont {P.}~\bibnamefont {Ondrejkovic}},\ and\ \bibinfo {author} {\bibfnamefont {V.}~\bibnamefont {Janovec}},\ }\bibfield  {title} {\bibinfo {title} {Symmetry guide to ferroaxial transitions},\ }\href {https://doi.org/10.1103/PhysRevLett.116.177602} {\bibfield  {journal} {\bibinfo  {journal} {Phys. Rev. Lett.}\ }\textbf {\bibinfo {volume} {116}},\ \bibinfo {pages} {177602} (\bibinfo {year} {2016})}\BibitemShut {NoStop}%
\bibitem [{\citenamefont {Cheong}\ \emph {et~al.}(2018)\citenamefont {Cheong}, \citenamefont {Talbayev}, \citenamefont {Kiryukhin},\ and\ \citenamefont {Saxena}}]{Cheong2018}%
  \BibitemOpen
  \bibfield  {author} {\bibinfo {author} {\bibfnamefont {S.-W.}\ \bibnamefont {Cheong}}, \bibinfo {author} {\bibfnamefont {D.}~\bibnamefont {Talbayev}}, \bibinfo {author} {\bibfnamefont {V.}~\bibnamefont {Kiryukhin}},\ and\ \bibinfo {author} {\bibfnamefont {A.}~\bibnamefont {Saxena}},\ }\bibfield  {title} {\bibinfo {title} {Broken symmetries, non-reciprocity, and multiferroicity},\ }\href {https://doi.org/10.1038/s41535-018-0092-5} {\bibfield  {journal} {\bibinfo  {journal} {npj Quantum Mater.}\ }\textbf {\bibinfo {volume} {3}},\ \bibinfo {pages} {19} (\bibinfo {year} {2018})}\BibitemShut {NoStop}%
\bibitem [{\citenamefont {Jin}\ \emph {et~al.}(2020)\citenamefont {Jin}, \citenamefont {Drueke}, \citenamefont {Li}, \citenamefont {Admasu}, \citenamefont {Owen}, \citenamefont {Day}, \citenamefont {Sun}, \citenamefont {Cheong},\ and\ \citenamefont {Zhao}}]{Jin2020}%
  \BibitemOpen
  \bibfield  {author} {\bibinfo {author} {\bibfnamefont {W.}~\bibnamefont {Jin}}, \bibinfo {author} {\bibfnamefont {E.}~\bibnamefont {Drueke}}, \bibinfo {author} {\bibfnamefont {S.}~\bibnamefont {Li}}, \bibinfo {author} {\bibfnamefont {A.}~\bibnamefont {Admasu}}, \bibinfo {author} {\bibfnamefont {R.}~\bibnamefont {Owen}}, \bibinfo {author} {\bibfnamefont {M.}~\bibnamefont {Day}}, \bibinfo {author} {\bibfnamefont {K.}~\bibnamefont {Sun}}, \bibinfo {author} {\bibfnamefont {S.-W.}\ \bibnamefont {Cheong}},\ and\ \bibinfo {author} {\bibfnamefont {L.}~\bibnamefont {Zhao}},\ }\bibfield  {title} {\bibinfo {title} {Observation of a ferro-rotational order coupled with second-order nonlinear optical fields},\ }\href {https://doi.org/10.1038/s41567-019-0695-1} {\bibfield  {journal} {\bibinfo  {journal} {Nat. Phys.}\ }\textbf {\bibinfo {volume} {16}},\ \bibinfo {pages} {42} (\bibinfo {year} {2020})}\BibitemShut {NoStop}%
\bibitem [{\citenamefont {Hayami}\ and\ \citenamefont {Kusunose}(2024)}]{HayamiKusunose2024}%
  \BibitemOpen
  \bibfield  {author} {\bibinfo {author} {\bibfnamefont {S.}~\bibnamefont {Hayami}}\ and\ \bibinfo {author} {\bibfnamefont {H.}~\bibnamefont {Kusunose}},\ }\bibfield  {title} {\bibinfo {title} {Unified description of electronic orderings and cross correlations by complete multipole representation},\ }\href {https://doi.org/10.7566/JPSJ.93.072001} {\bibfield  {journal} {\bibinfo  {journal} {J. Phys. Soc. Jpn.}\ }\textbf {\bibinfo {volume} {93}},\ \bibinfo {pages} {072001} (\bibinfo {year} {2024})}\BibitemShut {NoStop}%
\bibitem [{\citenamefont {Yang}\ \emph {et~al.}(2025)\citenamefont {Yang}, \citenamefont {Huang},\ and\ \citenamefont {Cheong}}]{Yang2025}%
  \BibitemOpen
  \bibfield  {author} {\bibinfo {author} {\bibfnamefont {J.}~\bibnamefont {Yang}}, \bibinfo {author} {\bibfnamefont {F.-T.}\ \bibnamefont {Huang}},\ and\ \bibinfo {author} {\bibfnamefont {S.-W.}\ \bibnamefont {Cheong}},\ }\bibfield  {title} {\bibinfo {title} {Unlocking magnetic ferro-rotational functionalities},\ }\href {https://doi.org/10.1088/1361-648X/adc5c3} {\bibfield  {journal} {\bibinfo  {journal} {J. Phys.: Condens. Matter}\ }\textbf {\bibinfo {volume} {37}},\ \bibinfo {pages} {195801} (\bibinfo {year} {2025})}\BibitemShut {NoStop}%
\bibitem [{\citenamefont {Kimura}(2026)}]{Kimura2026}%
  \BibitemOpen
  \bibfield  {author} {\bibinfo {author} {\bibfnamefont {T.}~\bibnamefont {Kimura}},\ }\bibfield  {title} {\bibinfo {title} {Ferroaxial order: Classification, symmetry, materials, and properties},\ }\bibfield  {journal} {\bibinfo  {journal} {Proc. Jpn. Acad., Ser. B}\ }\href {https://doi.org/10.2183/pjab.103.006} {10.2183/pjab.103.006} (\bibinfo {year} {2026}),\ \bibinfo {note} {advance publication}\BibitemShut {NoStop}%
\bibitem [{\citenamefont {Kaganov}(1979)}]{Kaganov1979}%
  \BibitemOpen
  \bibfield  {author} {\bibinfo {author} {\bibfnamefont {M.~I.}\ \bibnamefont {Kaganov}},\ }\bibfield  {title} {\bibinfo {title} {On the theory of kinetic phenomena in axially symmetric and low-symmetry crystals},\ }\href {http://jetp.ras.ru/cgi-bin/e/index/e/50/1/p128?a=list} {\bibfield  {journal} {\bibinfo  {journal} {Sov. Phys. JETP}\ }\textbf {\bibinfo {volume} {50}},\ \bibinfo {pages} {128} (\bibinfo {year} {1979})}\BibitemShut {NoStop}%
\bibitem [{\citenamefont {Grabner}(1960)}]{Grabner1960}%
  \BibitemOpen
  \bibfield  {author} {\bibinfo {author} {\bibfnamefont {L.}~\bibnamefont {Grabner}},\ }\bibfield  {title} {\bibinfo {title} {Longitudinal {Hall} effect},\ }\href {https://doi.org/10.1103/PhysRev.117.689} {\bibfield  {journal} {\bibinfo  {journal} {Phys. Rev.}\ }\textbf {\bibinfo {volume} {117}},\ \bibinfo {pages} {689} (\bibinfo {year} {1960})}\BibitemShut {NoStop}%
\bibitem [{\citenamefont {Nasu}\ and\ \citenamefont {Hayami}(2022)}]{Nasu2022}%
  \BibitemOpen
  \bibfield  {author} {\bibinfo {author} {\bibfnamefont {J.}~\bibnamefont {Nasu}}\ and\ \bibinfo {author} {\bibfnamefont {S.}~\bibnamefont {Hayami}},\ }\bibfield  {title} {\bibinfo {title} {Antisymmetric thermopolarization by electric toroidicity},\ }\href {https://doi.org/10.1103/PhysRevB.105.245125} {\bibfield  {journal} {\bibinfo  {journal} {Phys. Rev. B}\ }\textbf {\bibinfo {volume} {105}},\ \bibinfo {pages} {245125} (\bibinfo {year} {2022})}\BibitemShut {NoStop}%
\bibitem [{\citenamefont {Hayami}\ \emph {et~al.}(2023)\citenamefont {Hayami}, \citenamefont {Oiwa},\ and\ \citenamefont {Kusunose}}]{Hayami2023}%
  \BibitemOpen
  \bibfield  {author} {\bibinfo {author} {\bibfnamefont {S.}~\bibnamefont {Hayami}}, \bibinfo {author} {\bibfnamefont {R.}~\bibnamefont {Oiwa}},\ and\ \bibinfo {author} {\bibfnamefont {H.}~\bibnamefont {Kusunose}},\ }\bibfield  {title} {\bibinfo {title} {Unconventional {Hall} effect and magnetoresistance induced by metallic ferroaxial ordering},\ }\href {https://doi.org/10.1103/PhysRevB.108.085124} {\bibfield  {journal} {\bibinfo  {journal} {Phys. Rev. B}\ }\textbf {\bibinfo {volume} {108}},\ \bibinfo {pages} {085124} (\bibinfo {year} {2023})}\BibitemShut {NoStop}%
\bibitem [{\citenamefont {Inda}\ and\ \citenamefont {Hayami}(2023)}]{Inda2023}%
  \BibitemOpen
  \bibfield  {author} {\bibinfo {author} {\bibfnamefont {A.}~\bibnamefont {Inda}}\ and\ \bibinfo {author} {\bibfnamefont {S.}~\bibnamefont {Hayami}},\ }\bibfield  {title} {\bibinfo {title} {Nonlinear transverse magnetic susceptibility under electric toroidal dipole ordering},\ }\href {https://doi.org/10.7566/JPSJ.92.043701} {\bibfield  {journal} {\bibinfo  {journal} {J. Phys. Soc. Jpn.}\ }\textbf {\bibinfo {volume} {92}},\ \bibinfo {pages} {043701} (\bibinfo {year} {2023})}\BibitemShut {NoStop}%
\bibitem [{\citenamefont {Kurumaji}(2023)}]{Kurumaji2023}%
  \BibitemOpen
  \bibfield  {author} {\bibinfo {author} {\bibfnamefont {T.}~\bibnamefont {Kurumaji}},\ }\bibfield  {title} {\bibinfo {title} {Symmetry-based requirement for the measurement of electrical and thermal {Hall} conductivity under an in-plane magnetic field},\ }\href {https://doi.org/10.1103/PhysRevResearch.5.023138} {\bibfield  {journal} {\bibinfo  {journal} {Phys. Rev. Res.}\ }\textbf {\bibinfo {volume} {5}},\ \bibinfo {pages} {023138} (\bibinfo {year} {2023})}\BibitemShut {NoStop}%
\bibitem [{\citenamefont {Day-Roberts}\ \emph {et~al.}(2025)\citenamefont {Day-Roberts}, \citenamefont {Fernandes},\ and\ \citenamefont {Birol}}]{DayRoberts2025}%
  \BibitemOpen
  \bibfield  {author} {\bibinfo {author} {\bibfnamefont {E.}~\bibnamefont {Day-Roberts}}, \bibinfo {author} {\bibfnamefont {R.~M.}\ \bibnamefont {Fernandes}},\ and\ \bibinfo {author} {\bibfnamefont {T.}~\bibnamefont {Birol}},\ }\bibfield  {title} {\bibinfo {title} {Piezoresistivity as a fingerprint of ferroaxial transitions},\ }\href {https://doi.org/10.1103/PhysRevLett.134.016401} {\bibfield  {journal} {\bibinfo  {journal} {Phys. Rev. Lett.}\ }\textbf {\bibinfo {volume} {134}},\ \bibinfo {pages} {016401} (\bibinfo {year} {2025})}\BibitemShut {NoStop}%
\bibitem [{\citenamefont {Inda}\ and\ \citenamefont {Hayami}(2026)}]{Inda2026}%
  \BibitemOpen
  \bibfield  {author} {\bibinfo {author} {\bibfnamefont {A.}~\bibnamefont {Inda}}\ and\ \bibinfo {author} {\bibfnamefont {S.}~\bibnamefont {Hayami}},\ }\href@noop {} {\bibinfo {title} {Antisymmetric linear transverse magnetization and ferroaxial moments induced by geometry-driven electric field gradients}} (\bibinfo {year} {2026}),\ \Eprint {https://arxiv.org/abs/2605.09966} {arXiv:2605.09966 [cond-mat.mes-hall]} \BibitemShut {NoStop}%
\bibitem [{\citenamefont {Watanabe}\ \emph {et~al.}(2026)\citenamefont {Watanabe}, \citenamefont {Yu}, \citenamefont {Matsuda}, \citenamefont {Agterberg},\ and\ \citenamefont {Arita}}]{Watanabe2026}%
  \BibitemOpen
  \bibfield  {author} {\bibinfo {author} {\bibfnamefont {H.}~\bibnamefont {Watanabe}}, \bibinfo {author} {\bibfnamefont {Y.}~\bibnamefont {Yu}}, \bibinfo {author} {\bibfnamefont {J.}~\bibnamefont {Matsuda}}, \bibinfo {author} {\bibfnamefont {D.~F.}\ \bibnamefont {Agterberg}},\ and\ \bibinfo {author} {\bibfnamefont {R.}~\bibnamefont {Arita}},\ }\href@noop {} {\bibinfo {title} {Ferroaxial magnets: Time-reversal-even mirror symmetry violation from spin order}} (\bibinfo {year} {2026}),\ \Eprint {https://arxiv.org/abs/2603.12502} {arXiv:2603.12502 [cond-mat.mtrl-sci]} \BibitemShut {NoStop}%
\bibitem [{\citenamefont {Chatzikyriakou}\ \emph {et~al.}(2026)\citenamefont {Chatzikyriakou}, \citenamefont {Tsirkin}, \citenamefont {Pe{\~n}aranda}, \citenamefont {Pozo}, \citenamefont {Souza},\ and\ \citenamefont {de~Juan}}]{Chatzikyriakou2026}%
  \BibitemOpen
  \bibfield  {author} {\bibinfo {author} {\bibfnamefont {E.}~\bibnamefont {Chatzikyriakou}}, \bibinfo {author} {\bibfnamefont {S.}~\bibnamefont {Tsirkin}}, \bibinfo {author} {\bibfnamefont {F.}~\bibnamefont {Pe{\~n}aranda}}, \bibinfo {author} {\bibfnamefont {O.}~\bibnamefont {Pozo}}, \bibinfo {author} {\bibfnamefont {I.}~\bibnamefont {Souza}},\ and\ \bibinfo {author} {\bibfnamefont {F.}~\bibnamefont {de~Juan}},\ }\href@noop {} {\bibinfo {title} {Intrinsic longitudinal {Hall} effect in ferroaxial metals with high-order rotation axes}} (\bibinfo {year} {2026}),\ \Eprint {https://arxiv.org/abs/2611.32709} {arXiv:2611.32709 [cond-mat.mes-hall]} \BibitemShut {NoStop}%
\bibitem [{\citenamefont {Nakamura}\ \emph {et~al.}(2024)\citenamefont {Nakamura}, \citenamefont {Nishihaya}, \citenamefont {Ishizuka}, \citenamefont {Kriener}, \citenamefont {Watanabe},\ and\ \citenamefont {Uchida}}]{Nakamura2024}%
  \BibitemOpen
  \bibfield  {author} {\bibinfo {author} {\bibfnamefont {A.}~\bibnamefont {Nakamura}}, \bibinfo {author} {\bibfnamefont {S.}~\bibnamefont {Nishihaya}}, \bibinfo {author} {\bibfnamefont {H.}~\bibnamefont {Ishizuka}}, \bibinfo {author} {\bibfnamefont {M.}~\bibnamefont {Kriener}}, \bibinfo {author} {\bibfnamefont {Y.}~\bibnamefont {Watanabe}},\ and\ \bibinfo {author} {\bibfnamefont {M.}~\bibnamefont {Uchida}},\ }\bibfield  {title} {\bibinfo {title} {In-plane anomalous {Hall} effect associated with orbital magnetization: Measurements of low-carrier density films of a magnetic {Weyl} semimetal},\ }\href {https://doi.org/10.1103/PhysRevLett.133.236602} {\bibfield  {journal} {\bibinfo  {journal} {Phys. Rev. Lett.}\ }\textbf {\bibinfo {volume} {133}},\ \bibinfo {pages} {236602} (\bibinfo {year} {2024})}\BibitemShut {NoStop}%
\bibitem [{\citenamefont {Jiang}\ \emph {et~al.}(2026)\citenamefont {Jiang}, \citenamefont {Day-Roberts}, \citenamefont {Gonzalez}, \citenamefont {Das}, \citenamefont {Torchinsky}, \citenamefont {Birol}, \citenamefont {Fernandes},\ and\ \citenamefont {Fisher}}]{Jiang2026}%
  \BibitemOpen
  \bibfield  {author} {\bibinfo {author} {\bibfnamefont {Q.}~\bibnamefont {Jiang}}, \bibinfo {author} {\bibfnamefont {E.}~\bibnamefont {Day-Roberts}}, \bibinfo {author} {\bibfnamefont {B.}~\bibnamefont {Gonzalez}}, \bibinfo {author} {\bibfnamefont {A.}~\bibnamefont {Das}}, \bibinfo {author} {\bibfnamefont {D.~H.}\ \bibnamefont {Torchinsky}}, \bibinfo {author} {\bibfnamefont {T.}~\bibnamefont {Birol}}, \bibinfo {author} {\bibfnamefont {R.~M.}\ \bibnamefont {Fernandes}},\ and\ \bibinfo {author} {\bibfnamefont {I.~R.}\ \bibnamefont {Fisher}},\ }\href@noop {} {\bibinfo {title} {Evidence for ferroaxial order in {1T-TiSe$_2$} via elastoresistivity measurements}} (\bibinfo {year} {2026}),\ \Eprint {https://arxiv.org/abs/2603.14613} {arXiv:2603.14613 [cond-mat.str-el]} \BibitemShut {NoStop}%
\bibitem [{\citenamefont {Edwards}\ \emph {et~al.}(2026)\citenamefont {Edwards}, \citenamefont {Rosenberg}, \citenamefont {Maccari}, \citenamefont {Wen}, \citenamefont {Hu}, \citenamefont {Xu}, \citenamefont {Kim}, \citenamefont {Ryan}, \citenamefont {Fernandes}, \citenamefont {de~Juan}, \citenamefont {Gastiasoro},\ and\ \citenamefont {Chu}}]{Edwards2026}%
  \BibitemOpen
  \bibfield  {author} {\bibinfo {author} {\bibfnamefont {S.}~\bibnamefont {Edwards}}, \bibinfo {author} {\bibfnamefont {E.}~\bibnamefont {Rosenberg}}, \bibinfo {author} {\bibfnamefont {I.}~\bibnamefont {Maccari}}, \bibinfo {author} {\bibfnamefont {J.}~\bibnamefont {Wen}}, \bibinfo {author} {\bibfnamefont {C.}~\bibnamefont {Hu}}, \bibinfo {author} {\bibfnamefont {X.}~\bibnamefont {Xu}}, \bibinfo {author} {\bibfnamefont {J.-W.}\ \bibnamefont {Kim}}, \bibinfo {author} {\bibfnamefont {P.~J.}\ \bibnamefont {Ryan}}, \bibinfo {author} {\bibfnamefont {R.~M.}\ \bibnamefont {Fernandes}}, \bibinfo {author} {\bibfnamefont {F.}~\bibnamefont {de~Juan}}, \bibinfo {author} {\bibfnamefont {M.~N.}\ \bibnamefont {Gastiasoro}},\ and\ \bibinfo {author} {\bibfnamefont {J.-H.}\ \bibnamefont {Chu}},\ }\href@noop {} {\bibinfo {title} {Ferroaxial and nematic transitions in the charge density wave phase of {1T-TiSe$_2$}}} (\bibinfo {year} {2026}),\ \Eprint {https://arxiv.org/abs/2603.14614} {arXiv:2603.14614 [cond-mat.str-el]} \BibitemShut {NoStop}%
\bibitem [{\citenamefont {Okamura}\ \emph {et~al.}(2026)\citenamefont {Okamura}, \citenamefont {Kagawa}, \citenamefont {Nakamura}, \citenamefont {Nishihaya}, \citenamefont {Uchida}, \citenamefont {Minami}, \citenamefont {Arita},\ and\ \citenamefont {Takahashi}}]{Okamura2026}%
  \BibitemOpen
  \bibfield  {author} {\bibinfo {author} {\bibfnamefont {Y.}~\bibnamefont {Okamura}}, \bibinfo {author} {\bibfnamefont {T.}~\bibnamefont {Kagawa}}, \bibinfo {author} {\bibfnamefont {A.}~\bibnamefont {Nakamura}}, \bibinfo {author} {\bibfnamefont {S.}~\bibnamefont {Nishihaya}}, \bibinfo {author} {\bibfnamefont {M.}~\bibnamefont {Uchida}}, \bibinfo {author} {\bibfnamefont {S.}~\bibnamefont {Minami}}, \bibinfo {author} {\bibfnamefont {R.}~\bibnamefont {Arita}},\ and\ \bibinfo {author} {\bibfnamefont {Y.}~\bibnamefont {Takahashi}},\ }\href@noop {} {\bibinfo {title} {Transverse magneto-gyrotropy driven by spin-induced ferroaxiality}} (\bibinfo {year} {2026}),\ \Eprint {https://arxiv.org/abs/2610.20061} {arXiv:2610.20061 [cond-mat.mtrl-sci]} \BibitemShut {NoStop}%
\bibitem [{\citenamefont {Liu}\ and\ \citenamefont {Liu}(2026)}]{Liu2026}%
  \BibitemOpen
  \bibfield  {author} {\bibinfo {author} {\bibfnamefont {Y.}~\bibnamefont {Liu}}\ and\ \bibinfo {author} {\bibfnamefont {C.-C.}\ \bibnamefont {Liu}},\ }\bibfield  {title} {\bibinfo {title} {Antiferroaxial altermagnetism},\ }\href {https://doi.org/10.1103/21z4-c9p2} {\bibfield  {journal} {\bibinfo  {journal} {Phys. Rev. Lett.}\ }\textbf {\bibinfo {volume} {136}},\ \bibinfo {pages} {256709} (\bibinfo {year} {2026})}\BibitemShut {NoStop}%
\bibitem [{\citenamefont {Kimata}\ \emph {et~al.}(2019)\citenamefont {Kimata}, \citenamefont {Chen}, \citenamefont {Kondou}, \citenamefont {Sugimoto}, \citenamefont {Muduli}, \citenamefont {Ikhlas}, \citenamefont {Omori}, \citenamefont {Tomita}, \citenamefont {MacDonald}, \citenamefont {Nakatsuji},\ and\ \citenamefont {Otani}}]{Kimata2019}%
  \BibitemOpen
  \bibfield  {author} {\bibinfo {author} {\bibfnamefont {M.}~\bibnamefont {Kimata}}, \bibinfo {author} {\bibfnamefont {H.}~\bibnamefont {Chen}}, \bibinfo {author} {\bibfnamefont {K.}~\bibnamefont {Kondou}}, \bibinfo {author} {\bibfnamefont {S.}~\bibnamefont {Sugimoto}}, \bibinfo {author} {\bibfnamefont {P.~K.}\ \bibnamefont {Muduli}}, \bibinfo {author} {\bibfnamefont {M.}~\bibnamefont {Ikhlas}}, \bibinfo {author} {\bibfnamefont {Y.}~\bibnamefont {Omori}}, \bibinfo {author} {\bibfnamefont {T.}~\bibnamefont {Tomita}}, \bibinfo {author} {\bibfnamefont {A.~H.}\ \bibnamefont {MacDonald}}, \bibinfo {author} {\bibfnamefont {S.}~\bibnamefont {Nakatsuji}},\ and\ \bibinfo {author} {\bibfnamefont {Y.}~\bibnamefont {Otani}},\ }\bibfield  {title} {\bibinfo {title} {Magnetic and magnetic inverse spin {Hall} effects in a non-collinear antiferromagnet},\ }\href {https://doi.org/10.1038/s41586-018-0853-0} {\bibfield  {journal} {\bibinfo  {journal} {Nature (London)}\ }\textbf {\bibinfo {volume} {565}},\ \bibinfo {pages} {627} (\bibinfo {year} {2019})}\BibitemShut {NoStop}%
\bibitem [{\citenamefont {Mook}\ \emph {et~al.}(2020)\citenamefont {Mook}, \citenamefont {Neumann}, \citenamefont {Johansson}, \citenamefont {Henk},\ and\ \citenamefont {Mertig}}]{Mook2020}%
  \BibitemOpen
  \bibfield  {author} {\bibinfo {author} {\bibfnamefont {A.}~\bibnamefont {Mook}}, \bibinfo {author} {\bibfnamefont {R.~R.}\ \bibnamefont {Neumann}}, \bibinfo {author} {\bibfnamefont {A.}~\bibnamefont {Johansson}}, \bibinfo {author} {\bibfnamefont {J.}~\bibnamefont {Henk}},\ and\ \bibinfo {author} {\bibfnamefont {I.}~\bibnamefont {Mertig}},\ }\bibfield  {title} {\bibinfo {title} {Origin of the magnetic spin {Hall} effect: Spin current vorticity in the {Fermi} sea},\ }\href {https://doi.org/10.1103/PhysRevResearch.2.023065} {\bibfield  {journal} {\bibinfo  {journal} {Phys. Rev. Research}\ }\textbf {\bibinfo {volume} {2}},\ \bibinfo {pages} {023065} (\bibinfo {year} {2020})}\BibitemShut {NoStop}%
\bibitem [{\citenamefont {Lin}\ \emph {et~al.}(2025)\citenamefont {Lin}, \citenamefont {Zhang}, \citenamefont {Lu},\ and\ \citenamefont {Xie}}]{Lin2025}%
  \BibitemOpen
  \bibfield  {author} {\bibinfo {author} {\bibfnamefont {H.-J.}\ \bibnamefont {Lin}}, \bibinfo {author} {\bibfnamefont {S.-B.}\ \bibnamefont {Zhang}}, \bibinfo {author} {\bibfnamefont {H.-Z.}\ \bibnamefont {Lu}},\ and\ \bibinfo {author} {\bibfnamefont {X.~C.}\ \bibnamefont {Xie}},\ }\bibfield  {title} {\bibinfo {title} {{Coulomb} drag in altermagnets},\ }\href {https://doi.org/10.1103/PhysRevLett.134.136301} {\bibfield  {journal} {\bibinfo  {journal} {Phys. Rev. Lett.}\ }\textbf {\bibinfo {volume} {134}},\ \bibinfo {pages} {136301} (\bibinfo {year} {2025})}\BibitemShut {NoStop}%
\bibitem [{\citenamefont {Kuwabara}\ and\ \citenamefont {Nasu}(2026)}]{Kuwabara2026}%
  \BibitemOpen
  \bibfield  {author} {\bibinfo {author} {\bibfnamefont {A.}~\bibnamefont {Kuwabara}}\ and\ \bibinfo {author} {\bibfnamefont {J.}~\bibnamefont {Nasu}},\ }\href@noop {} {\bibinfo {title} {Antisymmetric thermoelectric effect driven by polarization mode coupling in ferroaxial metals without time-reversal symmetry breaking}} (\bibinfo {year} {2026}),\ \Eprint {https://arxiv.org/abs/2612.29794} {arXiv:2612.29794 [cond-mat.str-el]} \BibitemShut {NoStop}%
\bibitem [{\citenamefont {Brinkman}\ and\ \citenamefont {Elliott}(1966)}]{Brinkman1966}%
  \BibitemOpen
  \bibfield  {author} {\bibinfo {author} {\bibfnamefont {W.~F.}\ \bibnamefont {Brinkman}}\ and\ \bibinfo {author} {\bibfnamefont {R.~J.}\ \bibnamefont {Elliott}},\ }\bibfield  {title} {\bibinfo {title} {Theory of spin-space groups},\ }\href {https://doi.org/10.1098/rspa.1966.0211} {\bibfield  {journal} {\bibinfo  {journal} {Proc. R. Soc. London, Ser. A}\ }\textbf {\bibinfo {volume} {294}},\ \bibinfo {pages} {343} (\bibinfo {year} {1966})}\BibitemShut {NoStop}%
\bibitem [{\citenamefont {Litvin}\ and\ \citenamefont {Opechowski}(1974)}]{Litvin1974}%
  \BibitemOpen
  \bibfield  {author} {\bibinfo {author} {\bibfnamefont {D.~B.}\ \bibnamefont {Litvin}}\ and\ \bibinfo {author} {\bibfnamefont {W.}~\bibnamefont {Opechowski}},\ }\bibfield  {title} {\bibinfo {title} {Spin groups},\ }\href {https://doi.org/10.1016/0031-8914(74)90157-8} {\bibfield  {journal} {\bibinfo  {journal} {Physica}\ }\textbf {\bibinfo {volume} {76}},\ \bibinfo {pages} {538} (\bibinfo {year} {1974})}\BibitemShut {NoStop}%
\bibitem [{\citenamefont {Liu}\ \emph {et~al.}(2022)\citenamefont {Liu}, \citenamefont {Li}, \citenamefont {Han}, \citenamefont {Wan},\ and\ \citenamefont {Liu}}]{Liu2022}%
  \BibitemOpen
  \bibfield  {author} {\bibinfo {author} {\bibfnamefont {P.}~\bibnamefont {Liu}}, \bibinfo {author} {\bibfnamefont {J.}~\bibnamefont {Li}}, \bibinfo {author} {\bibfnamefont {J.}~\bibnamefont {Han}}, \bibinfo {author} {\bibfnamefont {X.}~\bibnamefont {Wan}},\ and\ \bibinfo {author} {\bibfnamefont {Q.}~\bibnamefont {Liu}},\ }\bibfield  {title} {\bibinfo {title} {{Spin-group symmetry in magnetic materials with negligible spin-orbit coupling}},\ }\href {https://link.aps.org/doi/10.1103/PhysRevX.12.021016} {\bibfield  {journal} {\bibinfo  {journal} {Phys. Rev. X}\ }\textbf {\bibinfo {volume} {12}},\ \bibinfo {pages} {021016} (\bibinfo {year} {2022})}\BibitemShut {NoStop}%
\bibitem [{\citenamefont {Yuan}\ \emph {et~al.}(2020)\citenamefont {Yuan}, \citenamefont {Wang}, \citenamefont {Luo}, \citenamefont {Rashba},\ and\ \citenamefont {Zunger}}]{Yuan2020}%
  \BibitemOpen
  \bibfield  {author} {\bibinfo {author} {\bibfnamefont {L.-D.}\ \bibnamefont {Yuan}}, \bibinfo {author} {\bibfnamefont {Z.}~\bibnamefont {Wang}}, \bibinfo {author} {\bibfnamefont {J.-W.}\ \bibnamefont {Luo}}, \bibinfo {author} {\bibfnamefont {E.~I.}\ \bibnamefont {Rashba}},\ and\ \bibinfo {author} {\bibfnamefont {A.}~\bibnamefont {Zunger}},\ }\bibfield  {title} {\bibinfo {title} {Giant momentum-dependent spin splitting in centrosymmetric low-{$Z$} antiferromagnets},\ }\href {https://doi.org/10.1103/PhysRevB.102.014422} {\bibfield  {journal} {\bibinfo  {journal} {Phys. Rev. B}\ }\textbf {\bibinfo {volume} {102}},\ \bibinfo {pages} {014422} (\bibinfo {year} {2020})}\BibitemShut {NoStop}%
\bibitem [{\citenamefont {Yuan}\ \emph {et~al.}(2021)\citenamefont {Yuan}, \citenamefont {Wang}, \citenamefont {Luo},\ and\ \citenamefont {Zunger}}]{Yuan2021}%
  \BibitemOpen
  \bibfield  {author} {\bibinfo {author} {\bibfnamefont {L.-D.}\ \bibnamefont {Yuan}}, \bibinfo {author} {\bibfnamefont {Z.}~\bibnamefont {Wang}}, \bibinfo {author} {\bibfnamefont {J.-W.}\ \bibnamefont {Luo}},\ and\ \bibinfo {author} {\bibfnamefont {A.}~\bibnamefont {Zunger}},\ }\bibfield  {title} {\bibinfo {title} {Prediction of low-{$Z$} collinear and noncollinear antiferromagnetic compounds having momentum-dependent spin splitting even without spin-orbit coupling},\ }\href {https://doi.org/10.1103/PhysRevMaterials.5.014409} {\bibfield  {journal} {\bibinfo  {journal} {Phys. Rev. Mater.}\ }\textbf {\bibinfo {volume} {5}},\ \bibinfo {pages} {014409} (\bibinfo {year} {2021})}\BibitemShut {NoStop}%
\bibitem [{\citenamefont {Turek}(2022)}]{Turek2022}%
  \BibitemOpen
  \bibfield  {author} {\bibinfo {author} {\bibfnamefont {I.}~\bibnamefont {Turek}},\ }\bibfield  {title} {\bibinfo {title} {Altermagnetism and magnetic groups with pseudoscalar electron spin},\ }\href {https://doi.org/10.1103/PhysRevB.106.094432} {\bibfield  {journal} {\bibinfo  {journal} {Phys. Rev. B}\ }\textbf {\bibinfo {volume} {106}},\ \bibinfo {pages} {094432} (\bibinfo {year} {2022})}\BibitemShut {NoStop}%
\bibitem [{\citenamefont {Shinohara}\ \emph {et~al.}(2024)\citenamefont {Shinohara}, \citenamefont {Togo}, \citenamefont {Watanabe}, \citenamefont {Nomoto}, \citenamefont {Tanaka},\ and\ \citenamefont {Arita}}]{Shinohara2024}%
  \BibitemOpen
  \bibfield  {author} {\bibinfo {author} {\bibfnamefont {K.}~\bibnamefont {Shinohara}}, \bibinfo {author} {\bibfnamefont {A.}~\bibnamefont {Togo}}, \bibinfo {author} {\bibfnamefont {H.}~\bibnamefont {Watanabe}}, \bibinfo {author} {\bibfnamefont {T.}~\bibnamefont {Nomoto}}, \bibinfo {author} {\bibfnamefont {I.}~\bibnamefont {Tanaka}},\ and\ \bibinfo {author} {\bibfnamefont {R.}~\bibnamefont {Arita}},\ }\bibfield  {title} {\bibinfo {title} {Algorithm for spin symmetry operation search},\ }\href {https://doi.org/10.1107/S2053273323009257} {\bibfield  {journal} {\bibinfo  {journal} {Acta Crystallogr., Sect. A}\ }\textbf {\bibinfo {volume} {80}},\ \bibinfo {pages} {94} (\bibinfo {year} {2024})}\BibitemShut {NoStop}%
\bibitem [{\citenamefont {Litvin}(1977)}]{Litvin1977}%
  \BibitemOpen
  \bibfield  {author} {\bibinfo {author} {\bibfnamefont {D.~B.}\ \bibnamefont {Litvin}},\ }\bibfield  {title} {\bibinfo {title} {Spin point groups},\ }\href {https://doi.org/10.1107/S0567739477000709} {\bibfield  {journal} {\bibinfo  {journal} {Acta Crystallogr., Sect. A}\ }\textbf {\bibinfo {volume} {33}},\ \bibinfo {pages} {279} (\bibinfo {year} {1977})}\BibitemShut {NoStop}%
\bibitem [{\citenamefont {D'Amico}\ and\ \citenamefont {Vignale}(2000)}]{DAmico2000}%
  \BibitemOpen
  \bibfield  {author} {\bibinfo {author} {\bibfnamefont {I.}~\bibnamefont {D'Amico}}\ and\ \bibinfo {author} {\bibfnamefont {G.}~\bibnamefont {Vignale}},\ }\bibfield  {title} {\bibinfo {title} {Theory of spin {Coulomb} drag in spin-polarized transport},\ }\href {https://doi.org/10.1103/PhysRevB.62.4853} {\bibfield  {journal} {\bibinfo  {journal} {Phys. Rev. B}\ }\textbf {\bibinfo {volume} {62}},\ \bibinfo {pages} {4853} (\bibinfo {year} {2000})}\BibitemShut {NoStop}%
\bibitem [{\citenamefont {Freimuth}\ \emph {et~al.}(2014)\citenamefont {Freimuth}, \citenamefont {Bl{\"{u}}gel},\ and\ \citenamefont {Mokrousov}}]{Freimuth2014}%
  \BibitemOpen
  \bibfield  {author} {\bibinfo {author} {\bibfnamefont {F.}~\bibnamefont {Freimuth}}, \bibinfo {author} {\bibfnamefont {S.}~\bibnamefont {Bl{\"{u}}gel}},\ and\ \bibinfo {author} {\bibfnamefont {Y.}~\bibnamefont {Mokrousov}},\ }\bibfield  {title} {\bibinfo {title} {{Spin-orbit torques in Co/Pt(111) and Mn/W(001) magnetic bilayers from first principles}},\ }\href {http://dx.doi.org/10.1103/PhysRevB.90.174423} {\bibfield  {journal} {\bibinfo  {journal} {Phys. Rev. B}\ }\textbf {\bibinfo {volume} {90}},\ \bibinfo {pages} {174423} (\bibinfo {year} {2014})}\BibitemShut {NoStop}%
\bibitem [{\citenamefont {\v{Z}elezn\'{y}}\ \emph {et~al.}(2017)\citenamefont {\v{Z}elezn\'{y}}, \citenamefont {Gao}, \citenamefont {Manchon}, \citenamefont {Freimuth}, \citenamefont {Mokrousov}, \citenamefont {Zemen}, \citenamefont {Ma\v{s}ek}, \citenamefont {Sinova},\ and\ \citenamefont {Jungwirth}}]{Zelezny2017SOT}%
  \BibitemOpen
  \bibfield  {author} {\bibinfo {author} {\bibfnamefont {J.}~\bibnamefont {\v{Z}elezn\'{y}}}, \bibinfo {author} {\bibfnamefont {H.}~\bibnamefont {Gao}}, \bibinfo {author} {\bibfnamefont {A.}~\bibnamefont {Manchon}}, \bibinfo {author} {\bibfnamefont {F.}~\bibnamefont {Freimuth}}, \bibinfo {author} {\bibfnamefont {Y.}~\bibnamefont {Mokrousov}}, \bibinfo {author} {\bibfnamefont {J.}~\bibnamefont {Zemen}}, \bibinfo {author} {\bibfnamefont {J.}~\bibnamefont {Ma\v{s}ek}}, \bibinfo {author} {\bibfnamefont {J.}~\bibnamefont {Sinova}},\ and\ \bibinfo {author} {\bibfnamefont {T.}~\bibnamefont {Jungwirth}},\ }\bibfield  {title} {\bibinfo {title} {{Spin-orbit torques in locally and globally noncentrosymmetric crystals: Antiferromagnets and ferromagnets}},\ }\href {http://link.aps.org/pdf/10.1103/PhysRevB.95.014403} {\bibfield  {journal} {\bibinfo  {journal} {Phys. Rev. B}\ }\textbf {\bibinfo {volume} {95}},\ \bibinfo {pages} {014403} (\bibinfo {year} {2017})}\BibitemShut {NoStop}%
\bibitem [{\citenamefont {Smr{\v{c}}ka}\ and\ \citenamefont {St{\v{r}}eda}(1977)}]{Smrcka1977}%
  \BibitemOpen
  \bibfield  {author} {\bibinfo {author} {\bibfnamefont {L.}~\bibnamefont {Smr{\v{c}}ka}}\ and\ \bibinfo {author} {\bibfnamefont {P.}~\bibnamefont {St{\v{r}}eda}},\ }\bibfield  {title} {\bibinfo {title} {Transport coefficients in strong magnetic fields},\ }\href {https://doi.org/10.1088/0022-3719/10/12/021} {\bibfield  {journal} {\bibinfo  {journal} {J. Phys. C: Solid State Phys.}\ }\textbf {\bibinfo {volume} {10}},\ \bibinfo {pages} {2153} (\bibinfo {year} {1977})}\BibitemShut {NoStop}%
\bibitem [{\citenamefont {Jonson}\ and\ \citenamefont {Mahan}(1980)}]{Jonson1980}%
  \BibitemOpen
  \bibfield  {author} {\bibinfo {author} {\bibfnamefont {M.}~\bibnamefont {Jonson}}\ and\ \bibinfo {author} {\bibfnamefont {G.~D.}\ \bibnamefont {Mahan}},\ }\bibfield  {title} {\bibinfo {title} {Mott's formula for the thermopower and the {Wiedemann-Franz} law},\ }\href {https://doi.org/10.1103/PhysRevB.21.4223} {\bibfield  {journal} {\bibinfo  {journal} {Phys. Rev. B}\ }\textbf {\bibinfo {volume} {21}},\ \bibinfo {pages} {4223} (\bibinfo {year} {1980})}\BibitemShut {NoStop}%
\bibitem [{SM()}]{SM}%
  \BibitemOpen
  \href@noop {} {}\bibinfo {note} {See Supplemental Material at [URL will be inserted by publisher] for the absence of the spin Hall response for static one-body Hamiltonians conserving the spin, the remark on the spin-flip scattering, the low-temperature behavior, the numerical methods and convergence, and the candidate materials, which includes Refs.~\cite{Zhang2018,Hu2025,Ogata2019,Yu2026,Schattner2016,Shi2006,Shitade2022,Shitade2025,Shitade2022b,Autieri2025,Flensberg1995,Allen1978,Kiely2021,Hofmann2023}.}\BibitemShut {Stop}%
\bibitem [{\citenamefont {Zhang}\ \emph {et~al.}(2018)\citenamefont {Zhang}, \citenamefont {{\v{Z}}elezn{\'y}}, \citenamefont {Sun}, \citenamefont {van~den Brink},\ and\ \citenamefont {Yan}}]{Zhang2018}%
  \BibitemOpen
  \bibfield  {author} {\bibinfo {author} {\bibfnamefont {Y.}~\bibnamefont {Zhang}}, \bibinfo {author} {\bibfnamefont {J.}~\bibnamefont {{\v{Z}}elezn{\'y}}}, \bibinfo {author} {\bibfnamefont {Y.}~\bibnamefont {Sun}}, \bibinfo {author} {\bibfnamefont {J.}~\bibnamefont {van~den Brink}},\ and\ \bibinfo {author} {\bibfnamefont {B.}~\bibnamefont {Yan}},\ }\bibfield  {title} {\bibinfo {title} {Spin {Hall} effect emerging from a noncollinear magnetic lattice without spin-orbit coupling},\ }\href {https://doi.org/10.1088/1367-2630/aad1eb} {\bibfield  {journal} {\bibinfo  {journal} {New J. Phys.}\ }\textbf {\bibinfo {volume} {20}},\ \bibinfo {pages} {073028} (\bibinfo {year} {2018})}\BibitemShut {NoStop}%
\bibitem [{\citenamefont {Hu}\ \emph {et~al.}(2025)\citenamefont {Hu}, \citenamefont {Janson}, \citenamefont {Felser}, \citenamefont {McClarty}, \citenamefont {van~den Brink},\ and\ \citenamefont {Vergniory}}]{Hu2025}%
  \BibitemOpen
  \bibfield  {author} {\bibinfo {author} {\bibfnamefont {M.}~\bibnamefont {Hu}}, \bibinfo {author} {\bibfnamefont {O.}~\bibnamefont {Janson}}, \bibinfo {author} {\bibfnamefont {C.}~\bibnamefont {Felser}}, \bibinfo {author} {\bibfnamefont {P.}~\bibnamefont {McClarty}}, \bibinfo {author} {\bibfnamefont {J.}~\bibnamefont {van~den Brink}},\ and\ \bibinfo {author} {\bibfnamefont {M.~G.}\ \bibnamefont {Vergniory}},\ }\bibfield  {title} {\bibinfo {title} {Spin {Hall} and {Edelstein} effects in chiral non-collinear altermagnets},\ }\href {https://doi.org/10.1038/s41467-025-64271-8} {\bibfield  {journal} {\bibinfo  {journal} {Nat. Commun.}\ }\textbf {\bibinfo {volume} {16}},\ \bibinfo {pages} {8529} (\bibinfo {year} {2025})}\BibitemShut {NoStop}%
\bibitem [{\citenamefont {Ogata}\ and\ \citenamefont {Fukuyama}(2019)}]{Ogata2019}%
  \BibitemOpen
  \bibfield  {author} {\bibinfo {author} {\bibfnamefont {M.}~\bibnamefont {Ogata}}\ and\ \bibinfo {author} {\bibfnamefont {H.}~\bibnamefont {Fukuyama}},\ }\bibfield  {title} {\bibinfo {title} {Range of validity of {Sommerfeld-Bethe} relation associated with {Seebeck} coefficient and phonon drag contribution},\ }\href {https://doi.org/10.7566/JPSJ.88.074703} {\bibfield  {journal} {\bibinfo  {journal} {J. Phys. Soc. Jpn.}\ }\textbf {\bibinfo {volume} {88}},\ \bibinfo {pages} {074703} (\bibinfo {year} {2019})}\BibitemShut {NoStop}%
\bibitem [{\citenamefont {Yu}\ \emph {et~al.}(2026)\citenamefont {Yu}, \citenamefont {Matsuda}, \citenamefont {Watanabe}, \citenamefont {Arita},\ and\ \citenamefont {Agterberg}}]{Yu2026}%
  \BibitemOpen
  \bibfield  {author} {\bibinfo {author} {\bibfnamefont {Y.}~\bibnamefont {Yu}}, \bibinfo {author} {\bibfnamefont {J.}~\bibnamefont {Matsuda}}, \bibinfo {author} {\bibfnamefont {H.}~\bibnamefont {Watanabe}}, \bibinfo {author} {\bibfnamefont {R.}~\bibnamefont {Arita}},\ and\ \bibinfo {author} {\bibfnamefont {D.~F.}\ \bibnamefont {Agterberg}},\ }\href@noop {} {\bibinfo {title} {Intrinsic longitudinal spin-conductivity from ferroaxial spin-symmetry breaking}} (\bibinfo {year} {2026}),\ \Eprint {https://arxiv.org/abs/2603.12330} {arXiv:2603.12330 [cond-mat.str-el]} \BibitemShut {NoStop}%
\bibitem [{\citenamefont {Schattner}\ \emph {et~al.}(2016)\citenamefont {Schattner}, \citenamefont {Oganesyan},\ and\ \citenamefont {Orgad}}]{Schattner2016}%
  \BibitemOpen
  \bibfield  {author} {\bibinfo {author} {\bibfnamefont {Y.}~\bibnamefont {Schattner}}, \bibinfo {author} {\bibfnamefont {V.}~\bibnamefont {Oganesyan}},\ and\ \bibinfo {author} {\bibfnamefont {D.}~\bibnamefont {Orgad}},\ }\bibfield  {title} {\bibinfo {title} {Transverse thermoelectric response as a probe for existence of quasiparticles},\ }\href {https://doi.org/10.1103/PhysRevB.94.235130} {\bibfield  {journal} {\bibinfo  {journal} {Phys. Rev. B}\ }\textbf {\bibinfo {volume} {94}},\ \bibinfo {pages} {235130} (\bibinfo {year} {2016})}\BibitemShut {NoStop}%
\bibitem [{\citenamefont {Shi}\ \emph {et~al.}(2006)\citenamefont {Shi}, \citenamefont {Zhang}, \citenamefont {Xiao},\ and\ \citenamefont {Niu}}]{Shi2006}%
  \BibitemOpen
  \bibfield  {author} {\bibinfo {author} {\bibfnamefont {J.}~\bibnamefont {Shi}}, \bibinfo {author} {\bibfnamefont {P.}~\bibnamefont {Zhang}}, \bibinfo {author} {\bibfnamefont {D.}~\bibnamefont {Xiao}},\ and\ \bibinfo {author} {\bibfnamefont {Q.}~\bibnamefont {Niu}},\ }\bibfield  {title} {\bibinfo {title} {Proper definition of spin current in spin-orbit coupled systems},\ }\href {https://doi.org/10.1103/PhysRevLett.96.076604} {\bibfield  {journal} {\bibinfo  {journal} {Phys. Rev. Lett.}\ }\textbf {\bibinfo {volume} {96}},\ \bibinfo {pages} {076604} (\bibinfo {year} {2006})}\BibitemShut {NoStop}%
\bibitem [{\citenamefont {Shitade}\ and\ \citenamefont {Tatara}(2022)}]{Shitade2022}%
  \BibitemOpen
  \bibfield  {author} {\bibinfo {author} {\bibfnamefont {A.}~\bibnamefont {Shitade}}\ and\ \bibinfo {author} {\bibfnamefont {G.}~\bibnamefont {Tatara}},\ }\bibfield  {title} {\bibinfo {title} {Spin accumulation without spin current},\ }\href {https://doi.org/10.1103/PhysRevB.105.L201202} {\bibfield  {journal} {\bibinfo  {journal} {Phys. Rev. B}\ }\textbf {\bibinfo {volume} {105}},\ \bibinfo {pages} {L201202} (\bibinfo {year} {2022})}\BibitemShut {NoStop}%
\bibitem [{\citenamefont {Shitade}(2025)}]{Shitade2025}%
  \BibitemOpen
  \bibfield  {author} {\bibinfo {author} {\bibfnamefont {A.}~\bibnamefont {Shitade}},\ }\bibfield  {title} {\bibinfo {title} {Intrinsic spin accumulation in the magnetic spin {Hall} effect},\ }\href {https://doi.org/10.1103/gxpm-2gkq} {\bibfield  {journal} {\bibinfo  {journal} {Phys. Rev. B}\ }\textbf {\bibinfo {volume} {112}},\ \bibinfo {pages} {174431} (\bibinfo {year} {2025})}\BibitemShut {NoStop}%
\bibitem [{\citenamefont {Shitade}(2022)}]{Shitade2022b}%
  \BibitemOpen
  \bibfield  {author} {\bibinfo {author} {\bibfnamefont {A.}~\bibnamefont {Shitade}},\ }\bibfield  {title} {\bibinfo {title} {Spin accumulation in the spin {Nernst} effect},\ }\href {https://doi.org/10.1103/PhysRevB.106.045203} {\bibfield  {journal} {\bibinfo  {journal} {Phys. Rev. B}\ }\textbf {\bibinfo {volume} {106}},\ \bibinfo {pages} {045203} (\bibinfo {year} {2022})}\BibitemShut {NoStop}%
\bibitem [{\citenamefont {Autieri}\ \emph {et~al.}(2025)\citenamefont {Autieri}, \citenamefont {Cuono}, \citenamefont {Chakraborty}, \citenamefont {Gentile},\ and\ \citenamefont {Black-Schaffer}}]{Autieri2025}%
  \BibitemOpen
  \bibfield  {author} {\bibinfo {author} {\bibfnamefont {C.}~\bibnamefont {Autieri}}, \bibinfo {author} {\bibfnamefont {G.}~\bibnamefont {Cuono}}, \bibinfo {author} {\bibfnamefont {D.}~\bibnamefont {Chakraborty}}, \bibinfo {author} {\bibfnamefont {P.}~\bibnamefont {Gentile}},\ and\ \bibinfo {author} {\bibfnamefont {A.~M.}\ \bibnamefont {Black-Schaffer}},\ }\bibfield  {title} {\bibinfo {title} {Conditions for orbital-selective altermagnetism in {Sr$_2$RuO$_4$}: Tight-binding model, similarities with cuprates, and implications for superconductivity},\ }\href {https://doi.org/10.1103/ssxp-gz9l} {\bibfield  {journal} {\bibinfo  {journal} {Phys. Rev. B}\ }\textbf {\bibinfo {volume} {112}},\ \bibinfo {pages} {014412} (\bibinfo {year} {2025})}\BibitemShut {NoStop}%
\bibitem [{\citenamefont {Flensberg}\ and\ \citenamefont {Hu}(1995)}]{Flensberg1995}%
  \BibitemOpen
  \bibfield  {author} {\bibinfo {author} {\bibfnamefont {K.}~\bibnamefont {Flensberg}}\ and\ \bibinfo {author} {\bibfnamefont {B.~Y.-K.}\ \bibnamefont {Hu}},\ }\bibfield  {title} {\bibinfo {title} {Plasmon enhancement of {Coulomb} drag in double-quantum-well systems},\ }\href {https://doi.org/10.1103/PhysRevB.52.14796} {\bibfield  {journal} {\bibinfo  {journal} {Phys. Rev. B}\ }\textbf {\bibinfo {volume} {52}},\ \bibinfo {pages} {14796} (\bibinfo {year} {1995})}\BibitemShut {NoStop}%
\bibitem [{\citenamefont {Allen}(1978)}]{Allen1978}%
  \BibitemOpen
  \bibfield  {author} {\bibinfo {author} {\bibfnamefont {P.~B.}\ \bibnamefont {Allen}},\ }\bibfield  {title} {\bibinfo {title} {New method for solving {Boltzmann's} equation for electrons in metals},\ }\href {https://doi.org/10.1103/PhysRevB.17.3725} {\bibfield  {journal} {\bibinfo  {journal} {Phys. Rev. B}\ }\textbf {\bibinfo {volume} {17}},\ \bibinfo {pages} {3725} (\bibinfo {year} {1978})}\BibitemShut {NoStop}%
\bibitem [{\citenamefont {Kiely}\ and\ \citenamefont {Mueller}(2021)}]{Kiely2021}%
  \BibitemOpen
  \bibfield  {author} {\bibinfo {author} {\bibfnamefont {T.~G.}\ \bibnamefont {Kiely}}\ and\ \bibinfo {author} {\bibfnamefont {E.~J.}\ \bibnamefont {Mueller}},\ }\bibfield  {title} {\bibinfo {title} {Transport in the two-dimensional {Fermi-Hubbard} model: Lessons from weak coupling},\ }\href {https://doi.org/10.1103/PhysRevB.104.165143} {\bibfield  {journal} {\bibinfo  {journal} {Phys. Rev. B}\ }\textbf {\bibinfo {volume} {104}},\ \bibinfo {pages} {165143} (\bibinfo {year} {2021})}\BibitemShut {NoStop}%
\bibitem [{\citenamefont {Hofmann}\ and\ \citenamefont {Gran}(2023)}]{Hofmann2023}%
  \BibitemOpen
  \bibfield  {author} {\bibinfo {author} {\bibfnamefont {J.}~\bibnamefont {Hofmann}}\ and\ \bibinfo {author} {\bibfnamefont {U.}~\bibnamefont {Gran}},\ }\bibfield  {title} {\bibinfo {title} {Anomalously long lifetimes in two-dimensional {Fermi} liquids},\ }\href {https://doi.org/10.1103/PhysRevB.108.L121401} {\bibfield  {journal} {\bibinfo  {journal} {Phys. Rev. B}\ }\textbf {\bibinfo {volume} {108}},\ \bibinfo {pages} {L121401} (\bibinfo {year} {2023})}\BibitemShut {NoStop}%
\bibitem [{\citenamefont {Weber}\ \emph {et~al.}(2005)\citenamefont {Weber}, \citenamefont {Gedik}, \citenamefont {Moore}, \citenamefont {Orenstein}, \citenamefont {Stephens},\ and\ \citenamefont {Awschalom}}]{Weber2005}%
  \BibitemOpen
  \bibfield  {author} {\bibinfo {author} {\bibfnamefont {C.~P.}\ \bibnamefont {Weber}}, \bibinfo {author} {\bibfnamefont {N.}~\bibnamefont {Gedik}}, \bibinfo {author} {\bibfnamefont {J.~E.}\ \bibnamefont {Moore}}, \bibinfo {author} {\bibfnamefont {J.}~\bibnamefont {Orenstein}}, \bibinfo {author} {\bibfnamefont {J.}~\bibnamefont {Stephens}},\ and\ \bibinfo {author} {\bibfnamefont {D.~D.}\ \bibnamefont {Awschalom}},\ }\bibfield  {title} {\bibinfo {title} {Observation of spin {Coulomb} drag in a two-dimensional electron gas},\ }\href {https://doi.org/10.1038/nature04206} {\bibfield  {journal} {\bibinfo  {journal} {Nature (London)}\ }\textbf {\bibinfo {volume} {437}},\ \bibinfo {pages} {1330} (\bibinfo {year} {2005})}\BibitemShut {NoStop}%
\bibitem [{\citenamefont {Badalyan}\ and\ \citenamefont {Vignale}(2009)}]{Badalyan2009}%
  \BibitemOpen
  \bibfield  {author} {\bibinfo {author} {\bibfnamefont {S.~M.}\ \bibnamefont {Badalyan}}\ and\ \bibinfo {author} {\bibfnamefont {G.}~\bibnamefont {Vignale}},\ }\bibfield  {title} {\bibinfo {title} {Spin {Hall} drag in electronic bilayers},\ }\href {https://doi.org/10.1103/PhysRevLett.103.196601} {\bibfield  {journal} {\bibinfo  {journal} {Phys. Rev. Lett.}\ }\textbf {\bibinfo {volume} {103}},\ \bibinfo {pages} {196601} (\bibinfo {year} {2009})}\BibitemShut {NoStop}%
\bibitem [{EM()}]{EM}%
  \BibitemOpen
  \href@noop {} {}\bibinfo {note} {See End Matter for the derivations.}\BibitemShut {Stop}%
\bibitem [{\citenamefont {Paul}\ and\ \citenamefont {Kotliar}(2003)}]{Paul2003}%
  \BibitemOpen
  \bibfield  {author} {\bibinfo {author} {\bibfnamefont {I.}~\bibnamefont {Paul}}\ and\ \bibinfo {author} {\bibfnamefont {G.}~\bibnamefont {Kotliar}},\ }\bibfield  {title} {\bibinfo {title} {Thermal transport for many-body tight-binding models},\ }\href {https://doi.org/10.1103/PhysRevB.67.115131} {\bibfield  {journal} {\bibinfo  {journal} {Phys. Rev. B}\ }\textbf {\bibinfo {volume} {67}},\ \bibinfo {pages} {115131} (\bibinfo {year} {2003})}\BibitemShut {NoStop}%
\bibitem [{\citenamefont {Kontani}(2003)}]{Kontani2003}%
  \BibitemOpen
  \bibfield  {author} {\bibinfo {author} {\bibfnamefont {H.}~\bibnamefont {Kontani}},\ }\bibfield  {title} {\bibinfo {title} {General formula for the thermoelectric transport phenomena based on {Fermi} liquid theory: Thermoelectric power, {Nernst} coefficient, and thermal conductivity},\ }\href {https://doi.org/10.1103/PhysRevB.67.014408} {\bibfield  {journal} {\bibinfo  {journal} {Phys. Rev. B}\ }\textbf {\bibinfo {volume} {67}},\ \bibinfo {pages} {014408} (\bibinfo {year} {2003})}\BibitemShut {NoStop}%
\bibitem [{\citenamefont {Freericks}\ \emph {et~al.}(2007)\citenamefont {Freericks}, \citenamefont {Zlati{\'c}},\ and\ \citenamefont {Shvaika}}]{Freericks2007}%
  \BibitemOpen
  \bibfield  {author} {\bibinfo {author} {\bibfnamefont {J.~K.}\ \bibnamefont {Freericks}}, \bibinfo {author} {\bibfnamefont {V.}~\bibnamefont {Zlati{\'c}}},\ and\ \bibinfo {author} {\bibfnamefont {A.~M.}\ \bibnamefont {Shvaika}},\ }\bibfield  {title} {\bibinfo {title} {Electronic thermal transport in strongly correlated multilayered nanostructures},\ }\href {https://doi.org/10.1103/PhysRevB.75.035133} {\bibfield  {journal} {\bibinfo  {journal} {Phys. Rev. B}\ }\textbf {\bibinfo {volume} {75}},\ \bibinfo {pages} {035133} (\bibinfo {year} {2007})}\BibitemShut {NoStop}%
\bibitem [{\citenamefont {Kusunose}\ \emph {et~al.}(2023)\citenamefont {Kusunose}, \citenamefont {Oiwa},\ and\ \citenamefont {Hayami}}]{Kusunose2023}%
  \BibitemOpen
  \bibfield  {author} {\bibinfo {author} {\bibfnamefont {H.}~\bibnamefont {Kusunose}}, \bibinfo {author} {\bibfnamefont {R.}~\bibnamefont {Oiwa}},\ and\ \bibinfo {author} {\bibfnamefont {S.}~\bibnamefont {Hayami}},\ }\bibfield  {title} {\bibinfo {title} {Symmetry-adapted modeling for molecules and crystals},\ }\href {https://doi.org/10.1103/PhysRevB.107.195118} {\bibfield  {journal} {\bibinfo  {journal} {Phys. Rev. B}\ }\textbf {\bibinfo {volume} {107}},\ \bibinfo {pages} {195118} (\bibinfo {year} {2023})}\BibitemShut {NoStop}%
\bibitem [{\citenamefont {Roig}\ \emph {et~al.}(2024)\citenamefont {Roig}, \citenamefont {Kreisel}, \citenamefont {Yu}, \citenamefont {Andersen},\ and\ \citenamefont {Agterberg}}]{Roig2024}%
  \BibitemOpen
  \bibfield  {author} {\bibinfo {author} {\bibfnamefont {M.}~\bibnamefont {Roig}}, \bibinfo {author} {\bibfnamefont {A.}~\bibnamefont {Kreisel}}, \bibinfo {author} {\bibfnamefont {Y.}~\bibnamefont {Yu}}, \bibinfo {author} {\bibfnamefont {B.~M.}\ \bibnamefont {Andersen}},\ and\ \bibinfo {author} {\bibfnamefont {D.~F.}\ \bibnamefont {Agterberg}},\ }\bibfield  {title} {\bibinfo {title} {Minimal models for altermagnetism},\ }\href {https://doi.org/10.1103/PhysRevB.110.144412} {\bibfield  {journal} {\bibinfo  {journal} {Phys. Rev. B}\ }\textbf {\bibinfo {volume} {110}},\ \bibinfo {pages} {144412} (\bibinfo {year} {2024})}\BibitemShut {NoStop}%
\bibitem [{\citenamefont {Giuliani}\ and\ \citenamefont {Quinn}(1982)}]{Giuliani1982}%
  \BibitemOpen
  \bibfield  {author} {\bibinfo {author} {\bibfnamefont {G.~F.}\ \bibnamefont {Giuliani}}\ and\ \bibinfo {author} {\bibfnamefont {J.~J.}\ \bibnamefont {Quinn}},\ }\bibfield  {title} {\bibinfo {title} {Lifetime of a quasiparticle in a two-dimensional electron gas},\ }\href {https://doi.org/10.1103/PhysRevB.26.4421} {\bibfield  {journal} {\bibinfo  {journal} {Phys. Rev. B}\ }\textbf {\bibinfo {volume} {26}},\ \bibinfo {pages} {4421} (\bibinfo {year} {1982})}\BibitemShut {NoStop}%
\bibitem [{\citenamefont {Sarkar}\ \emph {et~al.}(2026)\citenamefont {Sarkar}, \citenamefont {Sarkar},\ and\ \citenamefont {Agarwal}}]{Sarkar2026}%
  \BibitemOpen
  \bibfield  {author} {\bibinfo {author} {\bibfnamefont {S.}~\bibnamefont {Sarkar}}, \bibinfo {author} {\bibfnamefont {S.}~\bibnamefont {Sarkar}},\ and\ \bibinfo {author} {\bibfnamefont {A.}~\bibnamefont {Agarwal}},\ }\bibfield  {title} {\bibinfo {title} {Extrinsic spin splitter currents in altermagnets},\ }\href {https://doi.org/10.1103/tgqz-6j4l} {\bibfield  {journal} {\bibinfo  {journal} {Phys. Rev. B}\ }\textbf {\bibinfo {volume} {113}},\ \bibinfo {pages} {235419} (\bibinfo {year} {2026})}\BibitemShut {NoStop}%
\bibitem [{\citenamefont {Jiang}\ and\ \citenamefont {Yu}(2026)}]{Jiang2026b}%
  \BibitemOpen
  \bibfield  {author} {\bibinfo {author} {\bibfnamefont {Y.}~\bibnamefont {Jiang}}\ and\ \bibinfo {author} {\bibfnamefont {H.}~\bibnamefont {Yu}},\ }\href@noop {} {\bibinfo {title} {Spin-conserving and spin-flip magnetic scattering in the altermagnetic spin-splitter effect}} (\bibinfo {year} {2026}),\ \Eprint {https://arxiv.org/abs/2610.41414} {arXiv:2610.41414 [cond-mat.mes-hall]} \BibitemShut {NoStop}%
\bibitem [{\citenamefont {Gallego}\ \emph {et~al.}(2016{\natexlab{a}})\citenamefont {Gallego}, \citenamefont {Perez-Mato}, \citenamefont {Elcoro}, \citenamefont {Tasci}, \citenamefont {Hanson}, \citenamefont {Momma}, \citenamefont {Aroyo},\ and\ \citenamefont {Madariaga}}]{Gallego2016a}%
  \BibitemOpen
  \bibfield  {author} {\bibinfo {author} {\bibfnamefont {S.~V.}\ \bibnamefont {Gallego}}, \bibinfo {author} {\bibfnamefont {J.~M.}\ \bibnamefont {Perez-Mato}}, \bibinfo {author} {\bibfnamefont {L.}~\bibnamefont {Elcoro}}, \bibinfo {author} {\bibfnamefont {E.~S.}\ \bibnamefont {Tasci}}, \bibinfo {author} {\bibfnamefont {R.~M.}\ \bibnamefont {Hanson}}, \bibinfo {author} {\bibfnamefont {K.}~\bibnamefont {Momma}}, \bibinfo {author} {\bibfnamefont {M.~I.}\ \bibnamefont {Aroyo}},\ and\ \bibinfo {author} {\bibfnamefont {G.}~\bibnamefont {Madariaga}},\ }\bibfield  {title} {\bibinfo {title} {{MAGNDATA}: towards a database of magnetic structures. {I}. {The} commensurate case},\ }\href {https://doi.org/10.1107/S1600576716012863} {\bibfield  {journal} {\bibinfo  {journal} {J. Appl. Crystallogr.}\ }\textbf {\bibinfo {volume} {49}},\ \bibinfo {pages} {1750} (\bibinfo {year} {2016}{\natexlab{a}})}\BibitemShut {NoStop}%
\bibitem [{\citenamefont {Gallego}\ \emph {et~al.}(2016{\natexlab{b}})\citenamefont {Gallego}, \citenamefont {Perez-Mato}, \citenamefont {Elcoro}, \citenamefont {Tasci}, \citenamefont {Hanson}, \citenamefont {Aroyo},\ and\ \citenamefont {Madariaga}}]{Gallego2016b}%
  \BibitemOpen
  \bibfield  {author} {\bibinfo {author} {\bibfnamefont {S.~V.}\ \bibnamefont {Gallego}}, \bibinfo {author} {\bibfnamefont {J.~M.}\ \bibnamefont {Perez-Mato}}, \bibinfo {author} {\bibfnamefont {L.}~\bibnamefont {Elcoro}}, \bibinfo {author} {\bibfnamefont {E.~S.}\ \bibnamefont {Tasci}}, \bibinfo {author} {\bibfnamefont {R.~M.}\ \bibnamefont {Hanson}}, \bibinfo {author} {\bibfnamefont {M.~I.}\ \bibnamefont {Aroyo}},\ and\ \bibinfo {author} {\bibfnamefont {G.}~\bibnamefont {Madariaga}},\ }\bibfield  {title} {\bibinfo {title} {{MAGNDATA}: towards a database of magnetic structures. {II}. {The} incommensurate case},\ }\href {https://doi.org/10.1107/S1600576716015491} {\bibfield  {journal} {\bibinfo  {journal} {J. Appl. Crystallogr.}\ }\textbf {\bibinfo {volume} {49}},\ \bibinfo {pages} {1941} (\bibinfo {year} {2016}{\natexlab{b}})}\BibitemShut {NoStop}%
\bibitem [{\citenamefont {Oishi}\ \emph {et~al.}(2025)\citenamefont {Oishi}, \citenamefont {Taniguchi}, \citenamefont {Adroja}, \citenamefont {Le}, \citenamefont {Aouane}, \citenamefont {Onimaru}, \citenamefont {Umeo}, \citenamefont {Ishii},\ and\ \citenamefont {Takabatake}}]{Oishi2025}%
  \BibitemOpen
  \bibfield  {author} {\bibinfo {author} {\bibfnamefont {R.}~\bibnamefont {Oishi}}, \bibinfo {author} {\bibfnamefont {T.}~\bibnamefont {Taniguchi}}, \bibinfo {author} {\bibfnamefont {D.~T.}\ \bibnamefont {Adroja}}, \bibinfo {author} {\bibfnamefont {M.~D.}\ \bibnamefont {Le}}, \bibinfo {author} {\bibfnamefont {M.}~\bibnamefont {Aouane}}, \bibinfo {author} {\bibfnamefont {T.}~\bibnamefont {Onimaru}}, \bibinfo {author} {\bibfnamefont {K.}~\bibnamefont {Umeo}}, \bibinfo {author} {\bibfnamefont {I.}~\bibnamefont {Ishii}},\ and\ \bibinfo {author} {\bibfnamefont {T.}~\bibnamefont {Takabatake}},\ }\bibfield  {title} {\bibinfo {title} {{TbPt$_6$Al$_3$}: A rare-earth based $g$-wave altermagnet with a honeycomb structure},\ }\href {https://doi.org/10.1103/z1dg-d5fx} {\bibfield  {journal} {\bibinfo  {journal} {Phys. Rev. B}\ }\textbf {\bibinfo {volume} {112}},\ \bibinfo {pages} {094421} (\bibinfo {year} {2025})}\BibitemShut {NoStop}%
\bibitem [{\citenamefont {Tsujii}\ and\ \citenamefont {Mori}(2013)}]{Tsujii2013}%
  \BibitemOpen
  \bibfield  {author} {\bibinfo {author} {\bibfnamefont {N.}~\bibnamefont {Tsujii}}\ and\ \bibinfo {author} {\bibfnamefont {T.}~\bibnamefont {Mori}},\ }\bibfield  {title} {\bibinfo {title} {High thermoelectric power factor in a carrier-doped magnetic semiconductor {CuFeS$_2$}},\ }\href {https://doi.org/10.7567/APEX.6.043001} {\bibfield  {journal} {\bibinfo  {journal} {Appl. Phys. Express}\ }\textbf {\bibinfo {volume} {6}},\ \bibinfo {pages} {043001} (\bibinfo {year} {2013})}\BibitemShut {NoStop}%
\bibitem [{\citenamefont {Tippireddy}\ \emph {et~al.}(2022)\citenamefont {Tippireddy}, \citenamefont {Azough}, \citenamefont {{Vikram}}, \citenamefont {Tompkins}, \citenamefont {Bhui}, \citenamefont {Freer}, \citenamefont {Grau-Crespo}, \citenamefont {Biswas}, \citenamefont {Vaqueiro},\ and\ \citenamefont {Powell}}]{Tippireddy2022}%
  \BibitemOpen
  \bibfield  {author} {\bibinfo {author} {\bibfnamefont {S.}~\bibnamefont {Tippireddy}}, \bibinfo {author} {\bibfnamefont {F.}~\bibnamefont {Azough}}, \bibinfo {author} {\bibnamefont {{Vikram}}}, \bibinfo {author} {\bibfnamefont {F.~T.}\ \bibnamefont {Tompkins}}, \bibinfo {author} {\bibfnamefont {A.}~\bibnamefont {Bhui}}, \bibinfo {author} {\bibfnamefont {R.}~\bibnamefont {Freer}}, \bibinfo {author} {\bibfnamefont {R.}~\bibnamefont {Grau-Crespo}}, \bibinfo {author} {\bibfnamefont {K.}~\bibnamefont {Biswas}}, \bibinfo {author} {\bibfnamefont {P.}~\bibnamefont {Vaqueiro}},\ and\ \bibinfo {author} {\bibfnamefont {A.~V.}\ \bibnamefont {Powell}},\ }\bibfield  {title} {\bibinfo {title} {Tin-substituted chalcopyrite: An $n$-type sulfide with enhanced thermoelectric performance},\ }\href {https://doi.org/10.1021/acs.chemmater.2c00637} {\bibfield  {journal} {\bibinfo  {journal} {Chem. Mater.}\ }\textbf {\bibinfo {volume} {34}},\ \bibinfo {pages} {5860} (\bibinfo {year} {2022})}\BibitemShut {NoStop}%
\bibitem [{\citenamefont {Cui}\ \emph {et~al.}(2023)\citenamefont {Cui}, \citenamefont {Zeng}, \citenamefont {Cui}, \citenamefont {Yu},\ and\ \citenamefont {Yang}}]{Cui2023}%
  \BibitemOpen
  \bibfield  {author} {\bibinfo {author} {\bibfnamefont {Q.}~\bibnamefont {Cui}}, \bibinfo {author} {\bibfnamefont {B.}~\bibnamefont {Zeng}}, \bibinfo {author} {\bibfnamefont {P.}~\bibnamefont {Cui}}, \bibinfo {author} {\bibfnamefont {T.}~\bibnamefont {Yu}},\ and\ \bibinfo {author} {\bibfnamefont {H.}~\bibnamefont {Yang}},\ }\bibfield  {title} {\bibinfo {title} {Efficient spin {Seebeck} and spin {Nernst} effects of magnons in altermagnets},\ }\href {https://doi.org/10.1103/PhysRevB.108.L180401} {\bibfield  {journal} {\bibinfo  {journal} {Phys. Rev. B}\ }\textbf {\bibinfo {volume} {108}},\ \bibinfo {pages} {L180401} (\bibinfo {year} {2023})}\BibitemShut {NoStop}%
\bibitem [{\citenamefont {Gunnink}\ \emph {et~al.}(2026)\citenamefont {Gunnink}, \citenamefont {Sinova},\ and\ \citenamefont {Mook}}]{Gunnink2026}%
  \BibitemOpen
  \bibfield  {author} {\bibinfo {author} {\bibfnamefont {P.~M.}\ \bibnamefont {Gunnink}}, \bibinfo {author} {\bibfnamefont {J.}~\bibnamefont {Sinova}},\ and\ \bibinfo {author} {\bibfnamefont {A.}~\bibnamefont {Mook}},\ }\bibfield  {title} {\bibinfo {title} {Surface acoustic wave driven acoustic spin splitter in $d$-wave altermagnetic thin films},\ }\href {https://doi.org/10.1103/y71z-6q6j} {\bibfield  {journal} {\bibinfo  {journal} {Phys. Rev. Lett.}\ }\textbf {\bibinfo {volume} {136}},\ \bibinfo {pages} {116706} (\bibinfo {year} {2026})}\BibitemShut {NoStop}%
\bibitem [{\citenamefont {Rieger}\ \emph {et~al.}(2026)\citenamefont {Rieger}, \citenamefont {Wei{\ss}enhofer}, \citenamefont {Mankovsky},\ and\ \citenamefont {Oppeneer}}]{Rieger2026}%
  \BibitemOpen
  \bibfield  {author} {\bibinfo {author} {\bibfnamefont {P.}~\bibnamefont {Rieger}}, \bibinfo {author} {\bibfnamefont {M.}~\bibnamefont {Wei{\ss}enhofer}}, \bibinfo {author} {\bibfnamefont {S.}~\bibnamefont {Mankovsky}},\ and\ \bibinfo {author} {\bibfnamefont {P.~M.}\ \bibnamefont {Oppeneer}},\ }\href@noop {} {\bibinfo {title} {Spin and phonon angular momentum transport from magnon-phonon coupling in a $g$-wave altermagnet}} (\bibinfo {year} {2026}),\ \Eprint {https://arxiv.org/abs/2607.06792} {arXiv:2607.06792 [cond-mat.mtrl-sci]} \BibitemShut {NoStop}%
\bibitem [{\citenamefont {Seemann}\ \emph {et~al.}(2015)\citenamefont {Seemann}, \citenamefont {K{\"{o}}dderitzsch}, \citenamefont {Wimmer},\ and\ \citenamefont {Ebert}}]{Seemann2015}%
  \BibitemOpen
  \bibfield  {author} {\bibinfo {author} {\bibfnamefont {M.}~\bibnamefont {Seemann}}, \bibinfo {author} {\bibfnamefont {D.}~\bibnamefont {K{\"{o}}dderitzsch}}, \bibinfo {author} {\bibfnamefont {S.}~\bibnamefont {Wimmer}},\ and\ \bibinfo {author} {\bibfnamefont {H.}~\bibnamefont {Ebert}},\ }\bibfield  {title} {\bibinfo {title} {{Symmetry-imposed shape of linear response tensors}},\ }\href {https://link.aps.org/doi/10.1103/PhysRevB.92.155138} {\bibfield  {journal} {\bibinfo  {journal} {Phys. Rev. B}\ }\textbf {\bibinfo {volume} {92}},\ \bibinfo {pages} {155138} (\bibinfo {year} {2015})}\BibitemShut {NoStop}%
\bibitem [{\citenamefont {Grimmer}(2017)}]{Grimmer2017}%
  \BibitemOpen
  \bibfield  {author} {\bibinfo {author} {\bibfnamefont {H.}~\bibnamefont {Grimmer}},\ }\bibfield  {title} {\bibinfo {title} {{Thermoelectric transport properties in magnetically ordered crystals}},\ }\href {https://journals.iucr.org/paper?kx5060} {\bibfield  {journal} {\bibinfo  {journal} {Acta Cryst. A}\ }\textbf {\bibinfo {volume} {73}},\ \bibinfo {pages} {333} (\bibinfo {year} {2017})}\BibitemShut {NoStop}%
\bibitem [{\citenamefont {Kapustin}\ and\ \citenamefont {Spodyneiko}(2021)}]{Kapustin2021}%
  \BibitemOpen
  \bibfield  {author} {\bibinfo {author} {\bibfnamefont {A.}~\bibnamefont {Kapustin}}\ and\ \bibinfo {author} {\bibfnamefont {L.}~\bibnamefont {Spodyneiko}},\ }\bibfield  {title} {\bibinfo {title} {{Microscopic formulas for thermoelectric transport coefficients in lattice systems}},\ }\href {http://dx.doi.org/10.1103/PhysRevB.104.035150} {\bibfield  {journal} {\bibinfo  {journal} {Phys. Rev. B}\ }\textbf {\bibinfo {volume} {104}},\ \bibinfo {pages} {035150} (\bibinfo {year} {2021})}\BibitemShut {NoStop}%
\end{thebibliography}
\end{document}